\documentclass[11pt,a4paper]{article}
\usepackage[margin=27mm,top=26mm,bottom=27mm,headheight=15pt]{geometry}
\usepackage[T1]{fontenc}
\usepackage{xcolor,lmodern,amsmath,amssymb,amsthm,booktabs}
\usepackage[unicode,colorlinks=true,linkcolor=blue!45!black,citecolor=blue!45!black,urlcolor=blue!45!black]{hyperref}
\hypersetup{pdftitle={Equal Hamming Weights of Irreducible Polynomials over a Fixed Finite Field}}
\newcommand{\F}{\mathbb F}
\newcommand{\Z}{\mathbb Z}
\DeclareMathOperator{\ord}{ord}
\DeclareMathOperator{\rad}{rad}
\DeclareMathOperator{\lcm}{lcm}
\DeclareMathOperator{\wt}{wt}
\DeclareMathOperator{\EW}{EW}
\DeclareMathOperator{\Tr}{Tr}
\newtheorem{theorem}{Theorem}[section]
\newtheorem{proposition}[theorem]{Proposition}
\newtheorem{corollary}[theorem]{Corollary}
\newtheorem{lemma}[theorem]{Lemma}
\theoremstyle{definition}
\newtheorem{example}[theorem]{Example}
\newtheorem{definition}[theorem]{Definition}
\theoremstyle{remark}
\newtheorem{remark}[theorem]{Remark}
\numberwithin{equation}{section}
\allowdisplaybreaks[2]
\title{\bfseries Equal Hamming Weights of Irreducible Polynomials\\
over a Fixed Finite Field}
\author{Li Zhu$^{1}$ and Hongfeng Wu$^{2}$\thanks{Corresponding author. E-mail addresses: lizhumath@pku.edu.cn (L.~Zhu), whfmath@gmail.com (H.~Wu).}\\[4pt]
	\small $^{1}$School of Mathematical Sciences, Guizhou Normal University, Guiyang, China\\
	\small $^{2}$College of Science, North China University of Technology, Beijing, China}
\date{}
\begin{document}
\maketitle
\vspace{-3.5em}

\begin{abstract}
Let $\F_q$ be a fixed finite field of characteristic $p$. In this
paper, we give an effective parametrization, by reduced degree, of
the positive integers $r$ coprime to $q$ for which the irreducible
polynomials of order $r$ over $\F_q$ have the same Hamming weight.
For each positive integer $d$, the orders of reduced degree $d$
are partitioned into families indexed by certain divisors $m$ of
$(q^d-1)/(q-1)$. We describe each family by explicit conditions on
the prime exponents of $r$. For every $r$ in the family indexed by
$m$, we prove that the equal weight property holds if and only if
a certain polynomial over $\F_p$ determined by $q$ and $m$ is a monomial.
We also give an equivalent criterion in terms of integer congruences
and a formula for the weight distribution of the irreducible factors
of $\Phi_r(X)$. Using sparse multiples, we relate the weights at
different orders. We further give lower bounds for the number of
distinct weights and prove that, for every
sufficiently large prime $N$, each admissible weight in a central
interval of length proportional to $\sqrt{N\log N}$ is attained by
a primitive polynomial of degree $N$ over $\F_q$ with any prescribed
admissible constant term.
\end{abstract}

\noindent\textbf{Keywords.} Finite field, irreducible polynomial,
cyclotomic polynomial, Hamming weight, sparse multiple, primitive polynomial.

\smallskip
\noindent\textbf{2020 Mathematics Subject Classification.} 11T06, 11T55, 11N36.

\section{Introduction}

Let $\F_q$ be a finite field with $q$ elements, where $q$ is a power
of a prime number $p$, and let $r$ be a positive integer coprime to
$q$. It is well known that the monic irreducible polynomials of order
$r$ over $\F_q$ are precisely the monic irreducible factors of the
$r$th cyclotomic polynomial $\Phi_r(X)$ over $\F_q$. In particular,
all these polynomials have the same degree, which is equal to the
multiplicative order of $q$ modulo $r$.

The Hamming weight of a polynomial is defined to be the number of
its nonzero coefficients. In general, two irreducible polynomials of
the same order over $\F_q$ may have different Hamming weights. For
example, over $\F_2$ the two irreducible factors of $\Phi_{21}(X)$
both have Hamming weight $5$, whereas among the six irreducible factors
of $\Phi_{63}(X)$, two have Hamming weight $3$ and the other four
have Hamming weight $5$. In both cases the irreducible factors are
of degree $6$.

The problem of determining when all the irreducible polynomials of
the same order have equal Hamming weight arises naturally in the study of
constacyclic MDS codes. In \cite[Theorem 7.2]{EW}, Zhu and Wu proved that if the
generator polynomial of a nonzero constacyclic MDS code over
$\F_q$ is irreducible and of order $r$, then every irreducible
polynomial of order $r$ over $\F_q$ has full support. In particular,
all these polynomials have the same Hamming weight. For a fixed
positive integer $r>1$, they determined the prime powers $q$ coprime
to $r$ for which these polynomials have the same Hamming weight
\cite[Theorems 4.1 and 5.2]{EW}.

In this paper, we consider the following problem.

\medskip
\noindent\textbf{Problem.}
\textit{For a fixed finite field $\F_q$, determine all the positive
integers $r$ coprime to $q$ such that the irreducible polynomials of
order $r$ over $\F_q$ have the same Hamming weight.}
\medskip

For a given $r$, the criterion in \cite{EW} can be applied to decide
whether the above property holds. In order to obtain a classification
for a fixed $\F_q$, it is desirable to determine simultaneously all
the orders to which the same calculation applies. We illustrate this
point by returning to the above example. Let $a$ and $b$ be arbitrary
positive integers. We shall see that the irreducible polynomials of
order $3^a7^b$ over $\F_2$ have the same Hamming weight if and only if
$a=1$. In fact, the weight distribution for $3^a7^b$ coincides with
that for $21$ if $a=1$, and with that for $63$ if $a\ge2$.

Two properties of irreducible polynomials over finite fields are
useful in dealing with this problem. First, suppose that
$F(X)=G(X^h)$. Then the Hamming weights of $F(X)$ and $G(X)$ are
equal. It follows from the multiple equal-difference structure of
cyclotomic cosets \cite{MED} and the results on support periods in
\cite{Support} that the largest such $h$ is the same for all the
irreducible factors of $\Phi_r(X)$. Moreover, the corresponding
polynomials $G(X)$ are precisely the irreducible factors of
$\Phi_c(X)$, where $c=r/h$. We call their common degree $d$ the
\emph{reduced degree}. For general results on the factorization of
cyclotomic polynomials and of compositions of the form $G(X^h)$, we
refer to \cite{Graner}.

Second, let $\alpha$ be a root of $G(X)$. For any
$\lambda\in\F_q^\times$, the minimal polynomial of $\lambda\alpha$
over $\F_q$ has the same support as $G(X)$. This leads us to consider
the order of the image of $\alpha$ in the quotient group
$\overline{\F}_q^\times/\F_q^\times$, namely
\[
 m=\frac{c}{\gcd(c,q-1)}.
\]
This integer is the $q$-order of $\alpha$ in the terminology of
\cite[Theorem 4.4]{Hollmann}. For a fixed $q$, we prove that $m$
determines $d$ and the proportion of irreducible factors of
$\Phi_r(X)$ of each Hamming weight. Conversely, for a given $m$ we
determine all the possible values of $r$ by giving the range of
$v_\ell(r)$ for each prime number $\ell$.

It remains to determine for which $m$ the corresponding irreducible
polynomials have the same Hamming weight. For this purpose, we
express the coefficients of $G(X)$ in terms of $\alpha^{q-1}$ and
associate with $m$ a polynomial $R_m^*(Y)$ over the prime field
$\F_p$. We prove that the required equality holds if and only if
$R_m^*(Y)$ is a monomial. In this case the common Hamming weight
is $2+\deg R_m^*$. More generally, the degrees of certain greatest
common divisors involving $R_m^*(Y)$ give the number of irreducible
factors of each Hamming weight. For the use of elementary symmetric
functions in prescribing coefficients of irreducible polynomials,
we refer to \cite[Lemmas 4.1 and 4.2]{TW}.

Theorem~\ref{thm:classification} thus gives an effective
parametrization by reduced degree. For any given $d$, we need only
consider the divisors $m$ of $(q^d-1)/(q-1)$ satisfying
$\delta_q(m)=d$, where $\delta_q$ is defined in \eqref{eq:delta}.
The monomial criterion, or equivalently the congruence criterion
of Theorem~\ref{thm:integer}, decides the equal weight property
simultaneously for all the orders associated with a given $m$.
These families are disjoint and may be infinite. Thus we can decide
whether any prescribed $d$ occurs among orders with the equal weight
property. Two problems remain beyond this parametrization. The first
is to describe the full set of such degrees for a fixed $\F_q$.
The second is to characterize the corresponding $m$ in terms of their
arithmetic structure without testing the candidates individually.

The example of $21$ and $63$ shows that the equal weight property
need not be preserved when one passes from $r$ to a multiple of $r$.
The converse also fails. Over $\F_2$, the irreducible factors of
$\Phi_{31}(X)$ have Hamming weights $3$ and $5$, while those of
$\Phi_{155}(X)$ all have Hamming weight $11$. This leads us to
study the relation between the weights at orders $r$ and $r\ell$,
where $\ell$ is a prime not dividing $qr$.

The paper is organized as follows. In Section~\ref{sec:prelim}, we
recall some basic definitions and results and fix the notation used
throughout the paper. In Section~\ref{sec:classification}, we give
the parametrization of the orders $r$ and the criterion over $\F_p$.
In Section~\ref{sec:congruence}, we give an equivalent criterion in
terms of congruences of integers. Section~\ref{sec:examples} is
devoted to the determination of the orders $r$ with bounded reduced
degree over $\F_2$, $\F_3$ and $\F_5$. In Section~\ref{sec:sparse},
we use sparse multiples to compare the weights at $r$ and $r\ell$ and
obtain a criterion for the orders $31\ell$ over $\F_2$ under the
hypotheses of Theorem~\ref{thm:31}. In Section~\ref{sec:dist},
we give lower bounds for the number of distinct Hamming weights and
prove that the set of orders with the equal weight property is not
eventually periodic. Finally, in Section~\ref{sec:transfer}, we study
the weight distribution of primitive polynomials and, more generally,
of irreducible polynomials with prescribed order and constant term.
The estimates used in the last two sections are proved in
Appendices~\ref{app:sieve} and~\ref{app:local}.

\section{Preliminaries}\label{sec:prelim}

\subsection{Basic number theory}

Throughout this paper, unless otherwise stated, $p$ is a prime number,
$q=p^f$ for some positive integer $f$, and $r$ is a positive integer
coprime to $q$. We denote by $\Z/n\Z$ the ring of residue classes
modulo a positive integer $n$ and by $(\Z/n\Z)^\times$ its
multiplicative group of units. When there is no ambiguity, we
identify an integer with its residue class modulo $n$. If $m\mid n$,
the natural projection of $\Z/n\Z$ onto $\Z/m\Z$ induces a surjection
\[
 (\Z/n\Z)^\times\longrightarrow(\Z/m\Z)^\times.
\]
Indeed, this follows from the Chinese remainder theorem. In particular,
every element of $(\Z/m\Z)^\times$ has exactly $\varphi(n)/\varphi(m)$
preimages, where $\varphi$ is Euler's totient function.

Let $\ell$ be a prime number. We denote by $v_\ell(n)$ the $\ell$-adic
valuation of $n$. If $n=\ell_1^{a_1}\cdots\ell_t^{a_t}$, where
$\ell_1,\ldots,\ell_t$ are distinct primes and $a_i\ge1$, then the
radical of $n$ and the number of distinct prime divisors of $n$ are
given by
\[
 \rad(n)=\ell_1\cdots\ell_t,\qquad \omega(n)=t,
\]
respectively. In particular, $\rad(1)=1$ and $\omega(1)=0$.
We write $\ell^a\parallel n$ if $v_\ell(n)=a$. For any integer $u$
coprime to $n$, let $\ord_n(u)$ denote the multiplicative order of $u$
modulo $n$. We adopt the convention $\ord_1(u)=1$.

We shall use the following well-known lifting-the-exponent formulas
\cite[Lemmas 2.1 and 2.2]{ZLW}.

\begin{lemma}\label{lem:lte}
Let $u>1$ and $t\ge1$ be integers, and let $\ell$ be a prime divisor
of $u-1$.
\begin{enumerate}
\item[\normalfont(1)] If $\ell$ is odd, then
$v_\ell(u^t-1)=v_\ell(u-1)+v_\ell(t)$.
\item[\normalfont(2)] If $\ell=2$, then
\[
 v_2(u^t-1)=
 \begin{cases}
 v_2(u-1),&\text{if $t$ is odd},\\
 v_2(u-1)+v_2(u+1)+v_2(t)-1,&\text{if $t$ is even}.
 \end{cases}
\]
\end{enumerate}
\end{lemma}

For $i\ge0$, put
\[
 L_i=\frac{q^i-1}{q-1}.
\]
In particular, $L_0=0$ and $L_{i+1}=qL_i+1$. Since $L_i\equiv i
\pmod{q-1}$, we have $\gcd(L_i,q-1)=\gcd(i,q-1)$.

\subsection{Cyclotomic cosets and irreducible polynomials}

Let $\overline{\F}_q$ be an algebraic closure of $\F_q$. For a nonzero
element $\alpha$ of $\overline{\F}_q$, denote by $\ord(\alpha)$ the
multiplicative order of $\alpha$ and by $M_\alpha(X)$ the minimal
polynomial of $\alpha$ over $\F_q$. Let $F(X)$ be a monic irreducible
polynomial over $\F_q$ with $F(0)\ne0$. The least positive integer $r$
such that $F(X)\mid X^r-1$ is called the \emph{order} of $F(X)$ and
is denoted by $\ord(F)$. Clearly, $\ord(F)=\ord(\alpha)$ for any
root $\alpha$ of $F(X)$.

Fix a primitive $r$th root of unity $\zeta_r$ in $\overline{\F}_q$.
For $\gamma\in\Z/r\Z$, the $q$-cyclotomic coset modulo $r$
containing $\gamma$ is defined by
\[
 C_r(\gamma)=\{\gamma,\gamma q,\ldots,\gamma q^{\tau-1}\},
\]
where $\tau$ is the smallest positive integer such that
$\gamma q^\tau\equiv\gamma\pmod r$. Since the Galois group of a
finite extension of $\F_q$ is generated by the Frobenius automorphism
$\alpha\mapsto\alpha^q$, we have
\[
 M_{\zeta_r^\gamma}(X)
   =\prod_{i\in C_r(\gamma)}(X-\zeta_r^i).
\]
In particular, two elements $\gamma$ and $\gamma'$ give the same
minimal polynomial if and only if $C_r(\gamma)=C_r(\gamma')$.

Denote by $\Phi_r(X)$ the $r$th cyclotomic polynomial and also its
reduction over a finite field of characteristic coprime to $r$. Let
$\mathcal I_q(r)$ be the set of all monic irreducible polynomials of
order $r$ over $\F_q$. The following result follows immediately from
the above correspondence.

\begin{lemma}\label{lem:cosets}
Let $N=\ord_r(q)$ and let $\Gamma$ be a complete set of
representatives of the $q$-cyclotomic cosets contained in
$(\Z/r\Z)^\times$. Then
\[
 \Phi_r(X)=\prod_{\gamma\in\Gamma}M_{\zeta_r^\gamma}(X),
 \qquad
 \mathcal I_q(r)=\{M_{\zeta_r^\gamma}(X):\gamma\in\Gamma\}.
\]
Each of these irreducible factors has degree $N$ and
$|\mathcal I_q(r)|=\varphi(r)/N$.
\end{lemma}

A monic irreducible polynomial of degree $N$ over $\F_q$ is called
a \emph{primitive polynomial} if it has order $q^N-1$. Equivalently,
each of its roots generates the multiplicative group $\F_{q^N}^\times$.

For $\alpha\in\F_{q^N}$, the trace and norm of $\alpha$ over $\F_q$
are given by
\[
 \Tr_{\F_{q^N}/\F_q}(\alpha)=\sum_{i=0}^{N-1}\alpha^{q^i},
 \qquad
 \mathrm N_{\F_{q^N}/\F_q}(\alpha)
 =\prod_{i=0}^{N-1}\alpha^{q^i}=\alpha^{L_N}.
\]
If $\alpha$ has degree $N$ over $\F_q$, the constant term of
$M_\alpha(X)$ is $(-1)^N\alpha^{L_N}$.

\subsection{Hamming weights and projective orders}

For $F(X)=\sum_{i=0}^N f_iX^i$ over a field, the support and the
Hamming weight of $F(X)$ are defined by
\[
 \operatorname{supp}(F)=\{i:0\le i\le N,\ f_i\ne0\},
 \qquad \wt(F)=|\operatorname{supp}(F)|.
\]
We use $[X^i]F(X)$ to denote $f_i$. For $N>0$ and $f_0 f_N\ne0$,
put $s(F)=\gcd\{i>0:i\in\operatorname{supp}(F)\}$. Thus $s(F)$ is
the largest positive integer $h$ for which $F(X)=G(X^h)$ for some
polynomial $G(X)$. Clearly, $\wt(F)=\wt(G)$ in this case.

\begin{definition}\label{def:ew}
We say that $r$ has the \emph{equal weight property} over $\F_q$,
denoted by $\EW_q(r)$, if all the polynomials in $\mathcal I_q(r)$
have the same Hamming weight. We call
\[
 W_{q,r}(Z)=\sum_{F\in\mathcal I_q(r)} Z^{\wt(F)}
\]
the weight enumerator of the irreducible polynomials of order $r$
over $\F_q$ and put
$\nu_q(r)=|\{\wt(F):F\in\mathcal I_q(r)\}|$.
\end{definition}

It follows that $\EW_q(r)$ holds if and only if $\nu_q(r)=1$, or
equivalently, $W_{q,r}(Z)$ is a monomial. In particular,
$\EW_q(1)$ holds and $W_{q,1}(Z)=Z^2$.

Let $\ord(\alpha)=r$. The order of the residue class of $\alpha$
in $\overline{\F}_q^\times/\F_q^\times$ will be referred to as
the \emph{projective order} of $\alpha$. It is the smallest positive
integer $j$ such that $\alpha^j\in\F_q^\times$. Since the kernel of
$\beta\mapsto\beta^{q-1}$ is $\F_q^\times$, the projective order of
$\alpha$ equals
\begin{equation}\label{eq:projective}
 m_0=\ord(\alpha^{q-1})=\frac{r}{\gcd(r,q-1)}.
\end{equation}
In particular, $m_0\mid L_N$, where $N=\ord_r(q)$.

\begin{lemma}\label{lem:scalar}
Let $\ord(\alpha)=r$ and $N=\ord_r(q)$. Then the following
statements hold.
\begin{enumerate}
\item[\normalfont(1)] For any $\lambda\in\F_q^\times$,
\[
 M_{\lambda\alpha}(X)=\lambda^N M_\alpha(X/\lambda),\qquad
 M_{\alpha^{-1}}(X)=M_\alpha(0)^{-1}X^NM_\alpha(X^{-1}).
\]
In particular, $M_{\lambda\alpha}(X)$, $M_{\alpha^{-1}}(X)$ and
$M_{\alpha^p}(X)$ have the same Hamming weight as $M_\alpha(X)$.
\item[\normalfont(2)] As $\alpha$ runs through the primitive $r$th roots of
unity, $\alpha^{q-1}$ runs through the primitive $m_0$th roots of
unity, each occurring $\varphi(r)/\varphi(m_0)$ times. Any two
nonzero elements with the same $(q-1)$st power have minimal
polynomials over $\F_q$ with the same support.
\end{enumerate}
\end{lemma}
\begin{proof}
The first two identities follow by considering the conjugates of
$\lambda\alpha$ and $\alpha^{-1}$ over $\F_q$, respectively.
Moreover, $M_{\alpha^p}(X)$ is obtained by raising every coefficient
of $M_\alpha(X)$ to the $p$th power. This proves (1).

Since $\zeta_r^{q-1}$ has order $m_0$, the first assertion in (2)
follows from the surjectivity of the natural projection of
$(\Z/r\Z)^\times$ onto $(\Z/m_0\Z)^\times$. The second assertion
follows from (1), since the quotient of the two elements lies in
$\F_q^\times$.
\end{proof}

\subsection{Weight distributions}

Let $N>1$ be an integer. Denote by $\Pi_N$ the number of monic
irreducible polynomials of degree $N$ over $\F_q$, and by $I_q(N,k)$
the number of those of Hamming weight $k$. Counting the elements
of $\F_{q^N}$ according to their degrees over $\F_q$ and applying
M\"obius inversion, we obtain
\[
 q^N=\sum_{j\mid N}j\Pi_j,\qquad
 \Pi_N=\frac1N\sum_{j\mid N}\mu(j)q^{N/j},
\]
where $\Pi_1=q$ and $\mu$ is the M\"obius function.
We denote the weight distributions of all monic irreducible
polynomials of degree $N$ and of those of order $r$ with
$\ord_r(q)=N$ by $P_N$ and $Q_r$, respectively. Thus
\[
 P_N(k)=\frac{I_q(N,k)}{\Pi_N},\qquad
 Q_r(k)=\frac{[Z^k]W_{q,r}(Z)}{W_{q,r}(1)}
       =\frac{N}{\varphi(r)}[Z^k]W_{q,r}(Z).
\]
In particular, $P_N^*=Q_{q^N-1}$ is the weight distribution of
the primitive polynomials of degree $N$. For $a\in\F_q^\times$, let
$P_{N,a}$ and $Q_{r,a}$ denote the corresponding distributions
when the constant term is prescribed to be $(-1)^Na$, provided
that the sets in question are nonempty. In the case of primitive
polynomials, the admissible constant terms are precisely the elements
$(-1)^Na$ with $\ord(a)=q-1$. Indeed, the $L_N$th powers of the
primitive $(q^N-1)$st roots of unity are precisely the primitive
$(q-1)$st roots of unity.

For two distributions $P,Q$ on the integers, their total variation distance is
$d_{\rm TV}(P,Q)=\max_{A\subseteq\Z}|P(A)-Q(A)|$.

Every irreducible polynomial of degree $N>1$ has nonzero constant
term. Over $\F_2$, its Hamming weight is odd since it does not vanish
at $1$. Accordingly, we call an integer $k$ with $2\le k\le N+1$
an \emph{admissible weight} if $q>2$ or $k$ is odd. Put
\begin{equation}\label{eq:normalization}
 \mu_N=2+\frac{(N-1)(q-1)}q,\qquad
 \sigma_N=\frac{\sqrt{(N-1)(q-1)}}q,\qquad
 b_q=\begin{cases}2,&q=2,\\1,&q>2.\end{cases}
\end{equation}
Here $\mu_N$ and $\sigma_N$ are the mean and standard deviation of
the Hamming weight of a uniformly chosen monic polynomial of degree
$N$ with nonzero constant term, since its $N-1$ intermediate
coefficients are independent and uniformly distributed over $\F_q$.

\subsection{Dickson polynomials}

For $a\in\F_q^\times$, the Dickson polynomials of the first
kind are defined by $D_0(X,a)=2$, $D_1(X,a)=X$ and
$D_{j+1}(X,a)=XD_j(X,a)-aD_{j-1}(X,a)$ for $j\ge1$.
By induction on $j$, we have
\begin{equation}\label{eq:dickson}
 D_j(X+a/X,a)=X^j+a^jX^{-j}.
\end{equation}
This identity will be used to compute the Hamming weight of
$X^s B(X+a/X)$ in terms of the coefficients of $B(X)$ with respect to
the basis $1,D_1(X,a),\ldots,D_s(X,a)$ of the vector space of
polynomials of degree at most $s$.

\section{Classification by reduced degree}
\label{sec:classification}

In this section, we give a finite procedure for determining, for
each prescribed reduced degree, all the orders $r$ for which
$\EW_q(r)$ holds. We first introduce the integers and polynomials
occurring in the statement of the main result.

For a positive integer $r$ coprime to $q$, put
\begin{equation}\label{eq:degree}
 D_q(r)=
 \begin{cases}
 \lcm(2,\ord_{\rad(r)}(q)),&\text{if $q\equiv3\pmod4$ and $8\mid r$},\\
 \ord_{\rad(r)}(q),&\text{otherwise}.
 \end{cases}
\end{equation}
Similarly, for a positive integer $m$ coprime to $q$, put
\begin{equation}\label{eq:delta}
 \delta_q(m)=
 \begin{cases}
 \lcm(2,\ord_{\rad(m)}(q)),&\text{if $q\equiv3\pmod4$ and $4\mid m$},\\
 \ord_{\rad(m)}(q),&\text{otherwise}.
 \end{cases}
\end{equation}
We shall see that $D_q(r)$ is the degree of the irreducible
polynomial obtained from any $F(X)\in\mathcal I_q(r)$ by writing
$F(X)=G(X^{s(F)})$, and that $\delta_q(m)$ is the same degree
expressed in terms of the projective order $m$ of a root of $G(X)$.

For each positive integer $d$, let
\[
 \mathcal M_{q,d}=\{m\in\Z_{>0}:m\mid L_d,\ \delta_q(m)=d\}.
\]
An integer $m$ belonging to some $\mathcal M_{q,d}$ will be called
an \emph{admissible parameter}. The sets $\mathcal M_{q,d}$ are
pairwise disjoint. If $m\in\mathcal M_{q,d}$, then $\ord_m(q)=d$.
Indeed, $m\mid q^d-1$ implies $\ord_m(q)\mid d$. Conversely,
$\ord_{\rad(m)}(q)\mid\ord_m(q)$, and $\ord_m(q)$ is even if
$q\equiv3\pmod4$ and $4\mid m$.

We next introduce two families of polynomials which will be used
to determine the Hamming weight. Let $\alpha$ be a nonzero element of degree
$d$ over $\F_q$ and put $y=\alpha^{q-1}$. Since
$\alpha^{q^i}=\alpha y^{L_i}$, the $j$th elementary symmetric
function of the conjugates of $\alpha$ is $\alpha^j$ times the $j$th
elementary symmetric function of $y^{L_0},\ldots,y^{L_{d-1}}$.
This motivates the following definition. For $0\le j\le d$, define
$G_j(Y),E_j(Y)\in\Z[Y]$ by
\begin{equation}\label{eq:indicator}
 G_j(Y)=[T^j]\prod_{i=0}^{d-1}(1+TY^{L_i}),\qquad
 E_j(Y)=Y^jG_j(Y)^{q-1}.
\end{equation}
Then $E_j(y)$ is the $(q-1)$st power of the coefficient of $X^{d-j}$
in $M_\alpha(X)$. Hence the factor $1+(Z-1)E_j(y)$ is $1$ or $Z$
according as this coefficient is zero or nonzero. For
$m\in\mathcal M_{q,d}$, put
\begin{equation}\label{eq:Rstar}
 R_m(Y,Z)=\prod_{j=1}^{d-1}\big(1+(Z-1)E_j(Y)\big).
\end{equation}
Denote by $R_m^*(Y)$ the remainder of $R_m(Y,Y)$ upon division by
$\Phi_m(Y)$ over $\F_p$. Here and in what follows, the same notation
is used for an integral polynomial and its reduction modulo $p$.
When $d=1$, we have $m=1$ and $R_1^*(Y)=1$.

We are now in a position to state the main result of this paper.

\begin{theorem}\label{thm:classification}
Let $\F_q$ be a fixed finite field.
\begin{enumerate}
\item[\normalfont(1)] For each positive integer $d$ and each
$m\in\mathcal M_{q,d}$, let $\mathcal R_q(m)$ be the set of all
positive integers $r=gmh$, where the positive integers $g,h$
satisfy
\begin{equation}\label{eq:inverse}
 \begin{gathered}
 g\mid q-1,\qquad \gcd\big(m,(q-1)/g\big)=1,\qquad c=gm,\\
 \rad(h)\mid c,\qquad \gcd\big(h,(q^d-1)/c\big)=1,\\
 4\nmid h\quad\text{if }q^d\equiv3\pmod4.
 \end{gathered}
\end{equation}
Then each positive integer $r$ coprime to $q$ has a unique such
representation. More precisely,
\begin{equation}\label{eq:forward}
 \begin{gathered}
 d=D_q(r),\qquad c=\gcd(r,q^d-1),\qquad g=\gcd(r,q-1),\\
 m=c/g,\qquad h=r/c,\qquad \ord_r(q)=dh .
 \end{gathered}
\end{equation}
\item[\normalfont(2)] For any $r\in\mathcal R_q(m)$, the irreducible
polynomials of order $r$ over $\F_q$ have the same Hamming weight
if and only if $R_m^*(Y)$ is a monomial. In this case, their common
Hamming weight is $2+\deg R_m^*$.
\item[\normalfont(3)] For any $r\in\mathcal R_q(m)$ and $0\le k<d$, the number
of monic irreducible polynomials of order $r$ and Hamming weight
$2+k$ over $\F_q$ is
\begin{equation}\label{eq:histogram}
 [Z^{2+k}]W_{q,r}(Z)
  =\frac{\varphi(c)}{d\varphi(m)}
     \deg\gcd\big(\Phi_m(Y),R_m^*(Y)-Y^k\big).
\end{equation}
No other Hamming weights occur.
\end{enumerate}
\end{theorem}

We call $d$, $c$ and $m$ in \eqref{eq:forward} the \emph{reduced
degree}, the \emph{reduced order} and the \emph{reduced projective
order} associated with $r$, respectively. In the notation of
\eqref{eq:projective}, we have $m_0=mh$. For example, over $\F_3$,
the irreducible polynomials of orders $4$ and $8$ are all of degree
$2$, whereas their reduced degrees are $1$ and $2$, respectively.

It follows from Theorem~\ref{thm:classification} that the set of
orders in question is the disjoint union
\begin{equation}\label{eq:classunion}
 \{r\ge1:\gcd(r,q)=1,\ \EW_q(r)\}
   =\coprod_{d\ge1}\ \coprod_{\substack{m\in\mathcal M_{q,d}\\
                                       \wt(R_m^*)=1}}\mathcal R_q(m).
\end{equation}
For fixed $d$, the inner union in \eqref{eq:classunion} is obtained
by testing the finitely many $m\in\mathcal M_{q,d}$. If none passes
the test, no order of reduced degree $d$ has the equal weight
property. Otherwise, Corollary~\ref{cor:box} gives the ranges of the
prime exponents of all orders in the corresponding families
$\mathcal R_q(m)$. The outer union ranges over all $d\ge1$.
In particular, \eqref{eq:classunion} does not settle whether the
reduced degrees occurring in this union are bounded for a given $q$.

\subsection{The reduced degree and the reduced order}

The following lemma is the special case of the results in
\cite[Proposition 4.1]{MED} and
\cite[Theorems 4.7 and 4.11]{Support} concerning the irreducible
factors of $\Phi_r(X)$ over a finite field. For completeness, we
give a direct proof.

\begin{lemma}\label{lem:power}
Let $d=D_q(r)$, $c=\gcd(r,q^d-1)$ and $h=r/c$. Then
\[
 \ord_c(q)=d,\qquad \ord_r(q)=dh,\qquad
 \Phi_r(X)=\Phi_c(X^h).
\]
Moreover, the map
\[
 \mathcal I_q(c)\longrightarrow\mathcal I_q(r),\qquad
 G(X)\longmapsto G(X^h)
\]
is a bijection, and $s(G)=1$ for each $G(X)\in\mathcal I_q(c)$.
In particular, $s(F)=h$ for all $F(X)\in\mathcal I_q(r)$ and
$W_{q,r}(Z)=W_{q,c}(Z)$.
\end{lemma}
\begin{proof}
Put $Q=q^d$. Since $\rad(r)\mid Q-1$, we have $\rad(c)=\rad(r)$
and $\rad(h)\mid c$. It follows that
$\ord_{\rad(r)}(q)\mid\ord_c(q)\mid d$. If $q\equiv3\pmod4$ and
$8\mid r$, then $d$ is even and $8\mid Q-1$. Hence $8\mid c$ and
$\ord_c(q)$ is even. By \eqref{eq:degree}, we have $\ord_c(q)=d$
in either case.

We next determine $\ord_r(Q)$. Let $\ell$ be a prime divisor of
$h$. By the definition of $c$, we have
\[
 v_\ell(c)=v_\ell(Q-1),\qquad
 v_\ell(r)=v_\ell(Q-1)+v_\ell(h).
\]
If $\ell$ is odd, or if $\ell=2$ and $Q\equiv1\pmod4$,
Lemma~\ref{lem:lte} gives $v_\ell(Q^t-1)=v_\ell(Q-1)+v_\ell(t)$
for any positive integer $t$. If $\ell=2$ and $Q\equiv3\pmod4$,
then $d$ is odd and $q\equiv3\pmod4$. Now $2\mid h$ and
\eqref{eq:degree} imply $v_2(r)=2$, so $v_2(h)=1$. In this case,
$4\mid Q^t-1$ if and only if $2\mid t$. Consequently,
$r\mid Q^t-1$ if and only if $h\mid t$. Since $d=\ord_c(q)$ divides
$\ord_r(q)$, we conclude that $\ord_r(q)=dh$.

As $\rad(h)\mid c$, an element $\alpha$ has order $ch$ if and only
if $\alpha^h$ has order $c$. Hence $\Phi_r(X)=\Phi_c(X^h)$. For
$G(X)\in\mathcal I_q(c)$, every root of $G(X^h)$ has degree $dh$
over $\F_q$. Since $\deg G(X^h)=dh$, the polynomial $G(X^h)$ is
irreducible, which proves the asserted bijection.

Finally, suppose that a prime $\ell$ divides $s(G)$. Then
$G(X)=B(X^\ell)$ for some $B(X)\in\F_q[X]$. The separability of
$G(X)$ implies $\ell\ne p$. If $\beta$ is a root of $G(X)$, so is
$\xi\beta$ for each $\ell$th root of unity $\xi$. Taking quotients
of these roots, we see that $\ell\mid c$. If $v_\ell(c)=1$, we
can write $\beta=\xi_0\beta_0$, where $\ord(\xi_0)=\ell$ and
$\ord(\beta_0)=c/\ell$. It follows that $\beta_0$ is also a root
of $G(X)$, a contradiction. Thus $\ell^2\mid c$. The $\ell$th
powers of the roots of $G(X)$ form a single Frobenius orbit of size
$d/\ell$, whence $\ord_{c/\ell}(q)=d/\ell$. On the other hand,
$\rad(c/\ell)=\rad(r)$ and, if $q\equiv3\pmod4$ and $8\mid r$,
we have $4\mid c/\ell$. Hence $d\mid\ord_{c/\ell}(q)$ by
\eqref{eq:degree}, a contradiction. This completes the proof.
\end{proof}

\subsection{Proof of Theorem~\ref{thm:classification}}

\begin{proof}[Proof of \textup{(1)}]
Let $r$ be a positive integer coprime to $q$, and let $d,c,g,m,h$
be given by \eqref{eq:forward}. Since $q-1\mid q^d-1$, we have
$\gcd(c,q-1)=g$. Thus $\gcd(m,(q-1)/g)=1$, and $c\mid q^d-1$
implies $m\mid L_d$.

Every prime divisor of $c$ which does not divide $m$ is a divisor
of $q-1$. Therefore
$\ord_{\rad(m)}(q)=\ord_{\rad(c)}(q)=\ord_{\rad(r)}(q)$.
Moreover, if $q\equiv3\pmod4$, then $v_2(q-1)=1$ and
\[
 8\mid r\quad\Longleftrightarrow\quad 8\mid c
 \quad\Longleftrightarrow\quad 4\mid m.
\]
This explains the different divisibility conditions in
\eqref{eq:degree} and \eqref{eq:delta}. It follows that
$\delta_q(m)=d$. The conditions on $h$ in \eqref{eq:inverse}
follow from the definition of $c$ and the proof of Lemma~\ref{lem:power}.

Conversely, let $m\in\mathcal M_{q,d}$ and let $g,h$ satisfy
\eqref{eq:inverse}. Put $c=gm$ and $r=ch$. We have $c\mid q^d-1$
and
\[
 \gcd(r,q^d-1)=c,\qquad \gcd(r,q-1)=\gcd(c,q-1)=g.
\]
Since $\rad(h)\mid c$ and $g\mid q-1$, we have
$\ord_{\rad(r)}(q)=\ord_{\rad(m)}(q)$.

It remains to consider the case where $q\equiv3\pmod4$. If
$4\mid m$, then the condition $\gcd(m,(q-1)/g)=1$ implies $2\mid g$
and hence $8\mid r$. Suppose that $4\nmid m$. Then $v_2(c)\le2$.
If $d$ is even, $8\mid q^d-1$, so $h$ is odd by \eqref{eq:inverse}.
If $d$ is odd, $v_2(c)\le1$ and $4\nmid h$. In both cases $8\nmid r$.
Consequently, $D_q(r)=\delta_q(m)=d$. This proves that the parameters
are recovered uniquely from $r$ by \eqref{eq:forward}. The assertion
on $\ord_r(q)$ follows from Lemma~\ref{lem:power}.
\end{proof}

\begin{proof}[Proof of \textup{(2)} and \textup{(3)}]
Let $r=gmh\in\mathcal R_q(m)$ and $c=gm$. By Lemma~\ref{lem:power},
it suffices to determine the Hamming weights of the polynomials in
$\mathcal I_q(c)$. Let $\alpha$ be a primitive $c$th root of unity
and put $y=\alpha^{q-1}$. Then $\ord(y)=m$ and
$\alpha^{q^i}=\alpha y^{L_i}$. Hence
\begin{equation}\label{eq:coefficients}
 M_\alpha(X)=\prod_{i=0}^{d-1}(X-\alpha y^{L_i})
 =\sum_{j=0}^d(-1)^j\alpha^jG_j(y)X^{d-j}.
\end{equation}
As every coefficient of $M_\alpha(X)$ belongs to $\F_q$, we have
\[
 E_j(y)=\big((-1)^j\alpha^jG_j(y)\big)^{q-1}
 =\begin{cases}
 1,&\text{if }[X^{d-j}]M_\alpha(X)\ne0,\\
 0,&\text{if }[X^{d-j}]M_\alpha(X)=0.
 \end{cases}
\]
By Lemma~\ref{lem:scalar}, the integer
$k(y)=\wt(M_\alpha)-2$ depends only on $y$. By \eqref{eq:Rstar},
\begin{equation}\label{eq:evaluation}
 R_m(y,Z)=Z^{k(y)},\qquad R_m^*(y)=y^{k(y)},\qquad
 0\le k(y)<d=\ord_m(q)\le\varphi(m).
\end{equation}

Suppose first that $\EW_q(r)$ holds and that the common Hamming
weight is $2+k$. Then $R_m^*(Y)-Y^k$ vanishes at every primitive
$m$th root of unity. Since its degree is less than $\varphi(m)$,
we have $R_m^*(Y)=Y^k$.

Conversely, assume that $R_m^*(Y)=aY^i$ for some $a\in\F_p^\times$
and $0\le i<\varphi(m)$. By Lemma~\ref{lem:scalar}, we have
$k(y^{-1})=k(y)$. Applying \eqref{eq:evaluation} to $y$ and
$y^{-1}$ gives $a^2=1$. If $a=-1\ne1$, then $m$ is even and
$k(y)-i\equiv m/2\pmod m$. This is impossible since
$|k(y)-i|<\varphi(m)\le m/2$. Thus $a=1$ and $k(y)=i$ for every
primitive $m$th root $y$. This proves (2).

For $0\le k<d$, it follows from \eqref{eq:evaluation} that
$k(y)=k$ if and only if $R_m^*(y)=y^k$. Since $\Phi_m(Y)$ is
separable, the number of such $y$ is
$\deg\gcd(\Phi_m(Y),R_m^*(Y)-Y^k)$. By Lemma~\ref{lem:scalar},
each of them has exactly $\varphi(c)/\varphi(m)$ preimages among
the primitive $c$th roots of unity. Each polynomial in
$\mathcal I_q(c)$ has $d$ distinct roots. Dividing by $d$, we
obtain \eqref{eq:histogram}.
\end{proof}

\begin{remark}\label{rem:gcd}
By \eqref{eq:coefficients}, the common Hamming weight is $2+k$
if and only if
\[
 \prod_{j=1}^{d-1}\gcd\big(\Phi_m(Y),G_j(Y)\big)=\Phi_m(Y)^{d-1-k}
\]
in $\F_p[Y]$, where each greatest common divisor is taken to be
monic. Indeed, the multiplicity of a primitive $m$th root of unity
on the left-hand side equals the number of zero coefficients among
the $d-1$ intermediate coefficients of the corresponding minimal
polynomial. To compute the polynomials $G_j(Y)$ in \eqref{eq:indicator},
one starts with $G_0(Y)=1$ and $G_j(Y)=0$ for $j>0$. At the $i$th
step, $0\le i<d$, one replaces $G_j(Y)$ by
$G_j(Y)+Y^{L_i}G_{j-1}(Y)$ for $j=i+1,i,\ldots,1$. All the
computations may be carried out modulo $\Phi_m(Y)$ over $\F_p$.
\end{remark}

\begin{example}\label{ex:21}
Let $q=2$ and $r=3^a7^b$, where $a,b\ge1$. Then $d=6$ and
$L_d=63$. If $a=1$, we have $m=21$ and $R_{21}^*(Y)=Y^3$. If
$a\ge2$, then $m=63$, and the degrees of the greatest common divisors
in \eqref{eq:histogram}, for $k=0,\ldots,5$, are $0,12,0,24,0,0$,
respectively. Hence $\EW_2(3^a7^b)$ holds if and only if $a=1$.
\end{example}

\subsection{The prime factorizations of the orders}

For a given $m\in\mathcal M_{q,d}$, we now determine explicitly all
the integers in $\mathcal R_q(m)$. In particular, this enables us to
determine all the orders in \eqref{eq:classunion} having a prescribed
set of prime divisors.

\begin{corollary}\label{cor:box}
Let $m\in\mathcal M_{q,d}$. A positive integer $r$ belongs to
$\mathcal R_q(m)$ if and only if every prime divisor of $r$ divides
$m(q-1)$ and the following conditions hold.
\begin{enumerate}
\item[\normalfont(1)] For each prime divisor $\ell$ of $m(q-1)$, put
$a=v_\ell(m)$, $e_\ell=v_\ell(q-1)$ and $b=v_\ell(q^d-1)$. The
possible values of $v_\ell(r)$ are given in the following table.
\[
\begin{array}{cc}
\toprule
\text{Condition}&v_\ell(r)\\\midrule
a=0,\ b>e_\ell&0,1,\ldots,e_\ell\\
a=0,\ b=e_\ell&0,1,2,\ldots\\
0<a<b-e_\ell&e_\ell+a\\
0<a=b-e_\ell&b,b+1,\ldots\\\bottomrule
\end{array}
\]
\item[\normalfont(2)] If $q\equiv3\pmod4$ and $4\nmid m$, then $v_2(r)\le2$.
\end{enumerate}
Subject to these conditions, the exponents of distinct primes may
be chosen independently.
\end{corollary}
\begin{proof}
For $r\in\mathcal R_q(m)$, \eqref{eq:inverse} implies that every
prime divisor of $r$ divides $m(q-1)$. By \eqref{eq:forward},
\[
 v_\ell(m)=\max\{0,\min\{v_\ell(r),b\}-e_\ell\}.
\]
Solving this equality for $v_\ell(r)$ gives (1), and (2) follows
from the proof of Theorem~\ref{thm:classification}.

Conversely, if $r$ satisfies the stated conditions, then
$\ord_{\rad(r)}(q)=\ord_{\rad(m)}(q)$. If $q\equiv3\pmod4$,
condition (1) implies $8\mid r$ whenever $4\mid m$, and (2) gives
the converse. Thus $D_q(r)=d$. Applying \eqref{eq:forward} and the
above equality for each $\ell$, we obtain $r\in\mathcal R_q(m)$.
\end{proof}

\begin{corollary}\label{cor:fixedset}
Let $S$ be a finite set of primes different from $p$. All the orders
$r$ with $\EW_q(r)$ and with set of prime divisors $S$ can be
determined by finitely many applications of
Theorem~\ref{thm:classification}.
\end{corollary}
\begin{proof}
If $2\in S$ and $q\equiv3\pmod4$, we consider separately the cases
$v_2(r)\le2$ and $v_2(r)\ge3$. Otherwise no distinction is needed.
In each case $d=D_q(r)$ is fixed and $c$ can take at most
$\prod_{\ell\in S}v_\ell(q^d-1)$ values. Each $c$ determines
$m=c/\gcd(c,q-1)$. The result now follows from
Corollary~\ref{cor:box} by retaining precisely the positive
exponents for the primes in $S$ and setting all other exponents
equal to zero.
\end{proof}

\begin{remark}
Let $U$ be the set of primes whose exponents in
Corollary~\ref{cor:box} are unbounded, $t=|U|$, and $C$ the number
of possible choices of the remaining exponents. If $t>0$, then
\[
 \#\{r\in\mathcal R_q(m):r\le X\}=
 \frac{C(\log X)^t}{t!\prod_{\ell\in U}\log\ell}
 +O_{q,m}\big((1+\log X)^{t-1}\big).
\]
Indeed, for each choice of the bounded exponents, subtracting the
least possible value of each unbounded exponent reduces the problem
to counting nonnegative integral solutions of
$\sum_{\ell\in U}x_\ell\log\ell\le\log X+O_{q,m}(1)$. The unit
cubes based at these points contain the corresponding simplex and
are contained in the simplex obtained by increasing the right-hand
side by $\sum_{\ell\in U}\log\ell$. Comparing the volumes gives the
formula. If $t=0$, the number in question is equal to $C$ for all
sufficiently large $X$.
\end{remark}

\begin{corollary}\label{cor:primepowers}
Let $\ell\ne p$ be a prime number and let $a$ be a positive integer.
\begin{enumerate}
\item[\normalfont(1)] If $\ell\mid q-1$, then $\EW_q(\ell^a)$ holds. The
common Hamming weight is $2$, except when $q\equiv3\pmod4$,
$\ell=2$ and $a\ge3$, in which case it is $3$.
\item[\normalfont(2)] If $\ell$ is odd and $\ell\nmid q-1$, put
$b=v_\ell(q^{\ord_\ell(q)}-1)$. Then
$W_{q,\ell^a}(Z)=W_{q,\ell^{\min(a,b)}}(Z)$.
\end{enumerate}
\end{corollary}
\begin{proof}
In (1) we have $d=1$ except in the indicated case. In that case,
$d=2$ and $c=2^{\min\{a,v_2(q^2-1)\}}$. By Lemma~\ref{lem:power},
each $G(X)\in\mathcal I_q(c)$ is of degree $2$ and satisfies $s(G)=1$.
Thus its coefficient of $X$ is nonzero and $\wt(G)=3$. In (2) we have
$d=\ord_\ell(q)$ and $c=\ell^{\min(a,b)}$. Both assertions now
follow from Lemma~\ref{lem:power}.
\end{proof}

\section{A criterion in terms of integer congruences}\label{sec:congruence}

Let $m\in\mathcal M_{q,d}$ and let $r\in\mathcal R_q(m)$. For a
primitive $m$th root of unity $y$, the number of nonzero intermediate
coefficients in \eqref{eq:coefficients} is determined by the values of
$E_1(y),\ldots,E_{d-1}(y)$, each of which is either $0$ or $1$.
If we add these values in characteristic $p$, we obtain only the
residue class of this number modulo $p$. In this section, we lift
the corresponding idempotents to a ring of characteristic $p^s$
with $p^s\ge d$. In this way we obtain an equivalent criterion for
$\EW_q(r)$ involving only congruences of integers.

\subsection{Lifting the idempotents}

Let $s$ be the least positive integer such that $P=p^s\ge d$, and
let $\mathcal A=(\Z/P\Z)[Y]/(Y^m-1)$. We identify each element of
$\mathcal A$ with its representative of degree less than $m$. In
$\mathcal A$, put
\begin{equation}\label{eq:lift}
 e_j=E_j^{P/p},\qquad A=\sum_{j=1}^{d-1}e_j
   =\sum_{t=0}^{m-1}a_tY^t,\qquad
 V_m=\prod_{\ell\mid m}(1-Y^{m/\ell}),
\end{equation}
where $\ell$ runs through the distinct prime divisors of $m$. Let $u$
be the least nonnegative integer representing the constant term of
$V_m A$ in $\mathcal A$.

\begin{theorem}\label{thm:integer}
With the above notation, $\EW_q(r)$ holds if and only if
\begin{equation}\label{eq:integer}
 V_m A=uV_m\quad\text{in }\mathcal A.
\end{equation}
In this case the common Hamming weight is $2+u$. Moreover, for each
$t\in\Z/m\Z$, we have $a_{pt}=a_t=a_{-t}$.
\end{theorem}

\begin{proof}
We first show that $e_j$ is the unique idempotent of $\mathcal A$
whose reduction modulo $p$ coincides with that of $E_j$. We include
the argument for the lifting of idempotents used here
\cite[Corollary 4.8]{Lift}.

Let $y$ be any $m$th root of unity and choose $\alpha$ such that
$\alpha^{q-1}=y$. Since $m\mid L_d$, we have $\alpha^{q^d-1}=1$.
Thus $\prod_{i=0}^{d-1}(X-\alpha^{q^i})$ belongs to $\F_q[X]$,
even if some of the conjugates are repeated. The calculation in
\eqref{eq:coefficients} shows that $E_j(y)$ is either $0$ or $1$.
By the separability of $Y^m-1$, the image of $E_j$ in
$\mathcal A/p\mathcal A$ is an idempotent. If $x\equiv x'\pmod{p^a}$
for $a\ge1$, then $x^p\equiv(x')^p\pmod{p^{a+1}}$. Applying this
successively to $E_j^2\equiv E_j\pmod p$, we obtain $e_j^2=e_j$
in $\mathcal A$. For any two such lifts $e$ and $e'$, both
$e(1-e')$ and $e'(1-e)$ are idempotents in the nilpotent ideal
$p\mathcal A$. Hence they are zero, and $e=e'$.

Replacing $y$ by $y^p$ preserves $E_j(y)$, and replacing $y$ by
$y^{-1}$ interchanges $E_j(y)$ and $E_{d-j}(y)$. By the uniqueness
of the lifts, $A(Y^p)=A(Y)=A(Y^{-1})$. Comparing coefficients gives
$a_{pt}=a_t=a_{-t}$.

We next consider the images of $A$ and $e_j$ in
$S=(\Z/P\Z)[Y]/(\Phi_m(Y))$. For $J\subseteq\{1,\ldots,d-1\}$,
put
\[
 f_J=\prod_{j\in J}e_j\prod_{j\notin J}(1-e_j).
\]
The elements $f_J$ are pairwise orthogonal idempotents satisfying
$\sum_J f_J=1$ and $Af_J=|J|f_J$. Since $pS$ is nilpotent, $f_J\ne0$
if and only if its reduction modulo $p$ is nonzero. This is equivalent
to the existence of a primitive $m$th root $y$ for which
$J=\{j:E_j(y)=1,\ 1\le j<d\}$. In this case at least one coefficient
of the representative of $f_J$ of degree less than $\varphi(m)$ is
a unit in $\Z/P\Z$. It follows that, for $0\le v<P$,
\[
 A=v\ \text{in }S
 \quad\Longleftrightarrow\quad
 |J|\equiv v\pmod P\ \text{for every }J\text{ with }f_J\ne0.
\]
As $0\le |J|\le d-1<P$, these congruences are equivalent to the
equalities $|J|=v$. Hence the common weight is $2+v$ if and only
if $A=v$ in $S$.

Finally, we express the last equality in $\mathcal A$. For related
divisibility criteria for cyclotomic polynomials, see \cite{LL,DL}.
The factors $\Phi_b(Y)$, $b\mid m$, of $Y^m-1$ are pairwise
coprime modulo $p$ and hence generate pairwise comaximal ideals
over $\Z/P\Z$. In the Chinese remainder decomposition of
$\mathcal A$, $V_m$ is a unit in $S$ and vanishes in every other
component, since each proper divisor of $m$ divides some $m/\ell$.
Thus $A=v$ in $S$ if and only if $V_mA=vV_m$ in $\mathcal A$.

The constant term of $V_m$ in $\mathcal A$ is $1$. Indeed, in any
nonempty sum of distinct integers of the form $m/\ell$, choose one
summand $m/\ell_0$. Its $\ell_0$-adic valuation is strictly smaller
than those of the other summands. Hence the sum is not divisible by
$m$. Comparing constant terms, we obtain $v=u$, as desired.
\end{proof}

\begin{remark}
The integers $a_t$ in \eqref{eq:lift} can be computed by counting
subsets. Put $n_0=(q-1)P/p$. For $1\le j<d$, denote by $N_{j,t}$
the number of ordered $n_0$-tuples $(I_1,\ldots,I_{n_0})$ of
$j$-element subsets of $\{0,\ldots,d-1\}$ such that
\[
 jP/p+\sum_{b=1}^{n_0}\sum_{i\in I_b}L_i\equiv t\pmod m.
\]
Expanding \eqref{eq:indicator}, we have
$a_t\equiv\sum_{j=1}^{d-1}N_{j,t}\pmod P$. In particular, for a
given $d$, we may first compute $A$ modulo $Y^{L_d}-1$ and then
reduce it modulo $Y^m-1$ for each $m\in\mathcal M_{q,d}$.
\end{remark}

If $m=\ell^a$ is a prime power, then $V_m=1-Y^{\ell^{a-1}}$.
Consequently, \eqref{eq:integer} holds if and only if the coefficients
of $A-u$ are invariant under translation of their subscripts by
$\ell^{a-1}$ modulo $m$. In particular, if $m=\ell$ is prime, the
criterion takes the simple form
\begin{equation}\label{eq:prime-test}
 a_1=a_2=\cdots=a_{\ell-1}\quad\text{in }\Z/P\Z,
 \qquad u\equiv a_0-a_1\pmod P.
\end{equation}

\subsection{The action of Frobenius and inversion}

Let $G=(\Z/m\Z)^\times$ and $H=\langle p,-1\rangle$ be the subgroup
of $G$ generated by $p$ and $-1$. Fix a primitive $m$th root of
unity $\zeta_m$. By Lemma~\ref{lem:scalar}, $k(\zeta_m^v)$ is
constant as $v$ runs through a coset of $H$ in $G$. In particular,
$G=H$ is a sufficient condition for $\EW_q(r)$.

This observation also has the following interpretation. Consider the
graph whose vertices are the primitive $c$th roots of unity, where
$c=gm$ is the reduced order. Two vertices are joined if one is
obtained from the other by raising it to the $p$th power, taking
its inverse, or multiplying it by an element of $\F_q^\times$. For
two vertices $\zeta_c^i$ and $\zeta_c^j$, the last condition is
equivalent to $i\equiv j\pmod m$. Hence the connected components
are in one-to-one correspondence with the cosets of $H$ in $G$.
Identifying the roots in each $q$-cyclotomic coset does not change
the number of components, since $q$ is a power of $p$. For the
corresponding graph on the primitive $r$th roots of unity, the same
description holds with $m$ replaced by $m_0$ defined in
\eqref{eq:projective}.

For any admissible parameter $m$, we shall show that it
suffices to compare $[G:H]$ elements of $\Z/P\Z$. In the ring $S$
introduced in the proof of Theorem~\ref{thm:integer}, let
\[
 \Theta(Y)=\prod_{\ell^a\parallel m}\sum_{j=1}^a\ell^{j-1}Y^{m/\ell^j},
 \qquad B(Y)=\prod_{\ell^a\parallel m}
       \left(-1+\sum_{j=1}^aY^{-m/\ell^j}\right).
\]
Denote by $\Tr$ the trace of the finite free algebra $S$ over
$\Z/P\Z$. For each $v\in G$, put $D_v=\Tr(A B(Y^v))$.

\begin{proposition}\label{prop:dual}
Let $v_1=1,v_2,\ldots,v_t$ be a complete set of representatives of
the cosets of $H$ in $G$. Then $\EW_q(r)$ holds if and only if
$D_{v_1}=D_{v_2}=\cdots=D_{v_t}$. In this case the integer $u$ in
Theorem~\ref{thm:integer} satisfies
$u\equiv(-1)^{\omega(m)}m^{-1}D_1\pmod P$.
\end{proposition}
\begin{proof}
By reducing the trace in the integral cyclotomic algebra modulo $P$
and applying M\"obius inversion, we have
\[
 \Tr(Y^i)\equiv c_m(i)\pmod P,\qquad
 c_m(i)=\sum_{a\mid\gcd(m,i)}a\mu(m/a),
\]
where $c_m(i)$ is the Ramanujan sum. We claim that
\begin{equation}\label{eq:dual}
 \Tr\big(\Theta(Y^w)B(Y^v)\big)
 =\frac{m^2}{\rad(m)}\mathbf{1}_{\{w=v\}},\qquad w,v\in G.
\end{equation}
By the Chinese remainder theorem, it suffices to calculate the
contribution of each prime power $\ell^a\parallel m$. If the two
indices of summation are different, the corresponding root of
unity has order divisible by $\ell^2$, and its trace is zero. The
contribution of $-1$ and of the terms with equal indices is
\[
 \ell^{a-1}\left(1+\sum_{j=1}^a c_{\ell^j}(w-v)\right)
  =\ell^{2a-1}\mathbf{1}_{\{w\equiv v\bmod\ell^a\}}.
\]
Taking the product over all $\ell^a\parallel m$ gives \eqref{eq:dual}.

Since $p\nmid m$, the factor $m^2/\rad(m)$ is a unit in $\Z/P\Z$.
It follows that the two families in \eqref{eq:dual} form dual bases
of $S$ up to multiplication by this unit. By
Theorem~\ref{thm:integer}, $D_v$ is constant on each coset of $H$.
Moreover, $\Tr(B(Y^v))=(-1)^{\omega(m)}m$ for every $v\in G$.
Consequently, the $D_v$ are all equal if and only if $A$ is equal
in $S$ to the scalar $(-1)^{\omega(m)}m^{-1}D_1$. The assertion
now follows from Theorem~\ref{thm:integer} and its proof.
\end{proof}

\begin{example}
Let $q=2$. If $m=155$, then $P=32$ and we may take $1,3,9$ as the
representatives of $G/H$. We obtain $D_1=D_3=D_9=19$, whence
$u=9$ and the common Hamming weight is $11$. If $m=315$, then
$P=16$ and $D_1=13$, $D_{13}=5$. Thus $\EW_2(315)$ does not hold.
\end{example}

In Proposition~\ref{prop:dual}, one needs $[G:H]-1$ comparisons
after computing $A$ and the traces. In particular, the calculation
requires no division by $|H|$ in $\Z/P\Z$.

\subsection{The support of the polynomial \texorpdfstring{$R_m^*(Y)$}{R-m-star}}

Theorem~\ref{thm:classification} characterizes the case where
$\wt(R_m^*)=1$. We conclude this section by showing that
$\wt(R_m^*)$ cannot be equal to $2$.

\begin{proposition}\label{prop:gap}
Suppose that $\EW_q(r)$ does not hold. Write $D=\varphi(m)$ and
$R_m^*(Y)=Y^bB_0(Y)$, where $B_0(0)\ne0$. Then
$\deg B_0\ge D/2$ and $\wt(R_m^*)\ge3$.
\end{proposition}
\begin{proof}
Since $[G:H]\ge2$ and $q\in H$, we have $d=\ord_m(q)\le D/2$.
Put $s=\deg B_0$. By Theorem~\ref{thm:classification}, $s>0$.
It follows from \eqref{eq:evaluation} and $k(y^{-1})=k(y)$ that
\[
 \Phi_m(Y)\mid B_0(Y)Y^sB_0(Y^{-1})-Y^s .
\]
The polynomial on the right-hand side has degree $2s$, whence
$s\ge D/2$. Since $b+s<D$, we also have $b<D/2$.

Suppose that $B_0(Y)=a+a'Y^s$ with $aa'\ne0$. By the above
divisibility, $y^s+y^{-s}$ takes the same value at every primitive
$m$th root $y$. Fix a primitive $m$th root $\zeta$ and put
$e=k(\zeta)-b$. Then $\zeta^{vs}=\zeta^{\pm s}$ for each $v\in G$.
By \eqref{eq:evaluation},
\[
 \zeta^{v(k(\zeta^v)-b)}=a+a'\zeta^{vs}=\zeta^{\pm e}.
\]
Since $0\le k(\zeta^v)<d\le D/2$ and $0\le b<D/2$, each unit
multiple of $e$ modulo $m$ has an integral representative of absolute
value less than $D/2$. If the additive order of $e$ modulo $m$ is
$M>1$, these multiples form the set $(m/M)(\Z/M\Z)^\times$.
Dividing the representatives by $m/M$, we obtain $\varphi(M)$
distinct nonzero integers satisfying $|x|<DM/(2m)\le\varphi(M)/2$,
which is impossible. Here the last inequality follows from $M\mid m$.
If $M=1$, then $k(\zeta^v)=b$ for all $v\in G$, again a contradiction.
\end{proof}

\section{Explicit families over small finite fields}\label{sec:examples}

\subsection{Orders with bounded reduced degree}

In this section, we apply Theorems~\ref{thm:classification}
and~\ref{thm:integer} to determine all the orders with the equal
weight property over several small finite fields, subject to a bound
on the reduced degree. For each $m\in\mathcal M_{q,d}$, we write
$m(w)$ if the irreducible polynomials of order $r$ have common
Hamming weight $w$ for every $r\in\mathcal R_q(m)$. As in the
preceding section, let $G=(\Z/m\Z)^\times$ and $H=\langle p,-1\rangle$.
In Tables~\ref{tab:small} and~\ref{tab:continuation}, an asterisk
indicates that $[G:H]>1$. In these cases the equality of Hamming
weights does not follow from the transitivity of the action of $H$.

\begin{proposition}\label{prop:tables}
For $q=2,3$ and $5$, let $D=60,30$ and $20$, respectively. Then
the values of $m$ occurring in \eqref{eq:classunion} with $d\le D$
are precisely those given in Tables~\ref{tab:small}
and~\ref{tab:continuation}. Their numbers are $38,33$ and $19$,
respectively.
\end{proposition}

\begin{table}[tbp]
\centering
\caption{All equal-weight orders for $q=2$, $d\le16$, and $q=3$, $d\le6$.
Here $C=|\mathcal M_{q,d}|$. The exponents $a,b,e$ are arbitrary
positive integers subject to the indicated restrictions.}
\label{tab:small}
\small
\setlength{\tabcolsep}{4pt}
\begin{tabular}{@{}rrrl l@{}}
\toprule
$q$ & $d$ & $C$ & $m(w)$ & Root orders $r$\\
\midrule
2&1&1&$1(2)$&$1$\\
 &2&1&$3(3)$&$3^a$\\
 &3&1&$7(3)$&$7^a$\\
 &4&2&$5(5),15(3)$&$5^a,3^a5^b$\\
 &5&1&---&---\\
 &6&2&$21(5)$&$3\cdot7^a$\\
 &7&1&---&---\\
 &8&4&---&---\\
 &9&2&---&---\\
 &10&5&$11(11),33(5)^*$&$11^a,3^a11^b$\\
 &11&3&$23(7)$&$23^a$\\
 &12&15&$13(13),35(9),39(9),105(7)^*$&
 $13^a,5^a7^b,3\cdot13^a,3\cdot5^b7^e$\\
 &13&1&---&---\\
 &14&5&---&---\\
 &15&5&---&---\\
 &16&8&---&---\\
\midrule
3&1&1&$1(2)$&$1,2,4$\\
 &2&1&$4(3)$&$2^a,\ a\ge3$\\
 &3&1&---&---\\
 &4&4&$5(5),10(4),20(4)$&$2^i5^a,\ 0\le i\le3$\\
 &5&2&$11(5)$&$11,22,44$\\
 &6&7&$7(7),14(5)$&$2^i7^a,\ 0\le i\le2$\\
\bottomrule
\end{tabular}
\end{table}

\begin{proof}
We describe how the entries of the two tables are obtained.
For each $d$ with $1\le d\le D$, put $M=q^d-1$. Among the monic
polynomials $F(X)=\sum_{j=0}^d f_jX^j$ over $\F_q$ for which the
residue class $\xi$ of $X$ modulo $F(X)$ satisfies
\[
 \xi^M=1,\qquad \xi^{M/\ell}\ne1\quad
       \text{for each prime divisor }\ell\text{ of }M,
\]
we choose the one with the least value of $\sum_{j=0}^d f_jq^j$,
where $0\le f_j<q$. Then $\F_q[X]/(F(X))$ is a field since all
its $M$ nonzero elements are powers of $\xi$.

For each divisor $m$ of $L_d$ satisfying $\delta_q(m)=d$ and each
positive integer $a$ coprime to $m$, put $\alpha_a=\xi^{aL_d/m}$.
Then $\alpha_a^{q-1}$ has order $m$ and $\alpha_a$ has degree
$d$ over $\F_q$, since $\ord_m(q)=d$. As $a$ varies, the elements
$\alpha_a^{q-1}$ run through all the primitive $m$th roots of unity.
Write $w(a)=\wt(M_{\alpha_a})$. To compute $w(a)$, we count the
nonzero coefficients in the unique linear relation over $\F_q$
among $1,\alpha_a,\ldots,\alpha_a^d$ in which the coefficient of
$\alpha_a^d$ is $1$. By Lemma~\ref{lem:scalar} and
Theorem~\ref{thm:classification}, it suffices to determine whether
$w(a)=w(1)$ for every $a$ coprime to $m$.

For $q=2,3$ and $5$, the numbers of elements of
$\bigcup_{d=1}^D\mathcal M_{q,d}$ are $7120,1342$ and $900$,
respectively. We first discard $m$ if $w(a)\ne w(1)$ for some
$a$ coprime to $m$ with $2\le a\le J$. The results are given below.
For each pair $(d,m)$ in the last column, $J$ is the least such $a$.
\[
\begin{array}{crrrr}
 q& J& \text{discarded}&\text{remaining}&(d,m)\\ \hline
 2&29&7082&38&(60,75075)\\
 3&19&1309&33&(30,103334)\\
 5&31&881&19&(18,342)
\end{array}
\]
Every remaining $m$ is at most $285$. For each such $m$, direct
computation gives $w(a)=w(1)$ for all $a$ with $1\le a\le m$ and
$\gcd(a,m)=1$. This gives the entries $m(w)$ in the two tables.
Applying Corollary~\ref{cor:box}, we obtain the corresponding
orders $r$ in Table~\ref{tab:small}.
\end{proof}

\begin{table}[tbp]
\centering
\caption{The remaining values of $m$ in Proposition~\ref{prop:tables}
in increasing order. The reduced degree is $\delta_q(m)$.
For the entries marked with an asterisk, $[G:H]=2$ except for
$q=2$ and $m=155$, in which case $[G:H]=3$.}
\label{tab:continuation}
\small
\setlength{\tabcolsep}{4pt}
\begin{tabular}{@{}crl@{}}
\toprule
$q$ & Range of $d$ & $m(w)$\\
\midrule
2&$17$--$60$&$19(19),29(29),37(37),47(15),53(53),55(13),59(59)$\\
&&$61(61),69(11),71(15),77(19),79(23),87(19),95(19)$\\
&&$103(27),111(21),115(23),123(13)^*,141(23),143(31)$\\
&&$155(11)^*,159(23),165(11)^*,183(33),285(21)^*$\\
\midrule
3&$7$--$30$&$17(17),19(19),23(8),29(29),31(31),34(10),35(10)$\\
&&$38(13),44(7),47(14),55(16),58(19),59(23),62(29)$\\
&&$65(10)^*,68(11),70(10),77(23),85(12)^*,92(15),109(18)^*$\\
&&$110(15),116(22),154(26),232(20)^*$\\
\midrule
5&$1$--$20$&$1(2),3(3),6(3),7(7),11(6),14(7),17(17)$\\
&&$19(9),29(13)^*,33(10),34(14),51(11),57(14),66(9)$\\
&&$68(15),102(13),114(16),136(16)^*,246(18)^*$\\
\bottomrule
\end{tabular}
\end{table}

\begin{remark}
For each of the $90$ pairs $(q,m)$ in Proposition~\ref{prop:tables},
we also verified \eqref{eq:integer}. For $q=2$, $d\le12$ and for $q=3$,
$d\le6$, the same lists are obtained by enumerating the monic
irreducible polynomials $F(X)$ of degree $d$ with $F(0)\ne0$
and $s(F)=1$.

We also computed the weight enumerators directly for $1\le r\le150$,
$\gcd(q,r)=1$ and
\[
 q\in\{2,3,4,5,7,8,9,11,13,16,25,27,32,49,81\}.
\]
Write $q=p^f$, $e=\ord_r(p)$ and $N=\ord_r(q)$. We first factor
$\Phi_r(T)$ over $\F_p$. For each monic irreducible factor $P(T)$,
let $\alpha$ be the residue class of $T$ in $K=\F_p[T]/(P(T))$.
We form the product of the linear factors corresponding to the
$q$-cyclotomic coset of $1$ modulo $r$,
\[
 G_P(X)=\prod_{i=0}^{N-1}(X-\alpha^{q^i}).
\]
Viewing $K$ in $\overline{\F}_q$, we see that the coefficients of
$G_P(X)$ lie in $K\cap\F_q$, since they are fixed by the $q$th
power map. The $p$-orbit of $\alpha$ splits into
$e/N=\gcd(e,f)$ distinct $q$-orbits, represented by $\alpha^{p^j}$
for $0\le j<e/N$. Hence the monic irreducible factors of $P(X)$
over $\F_q$ are obtained from $G_P(X)$ by raising its coefficients
to the $p^j$th power for these values of $j$. They have the same
support. Thus $P$ contributes $(e/N)Z^{\wt(G_P)}$ to $W_{q,r}(Z)$.

For example, $\Phi_5(X)$ is irreducible over $\F_2$, while over
$\F_4=\F_2(\omega)$, where $\omega^2+\omega+1=0$, we have
\[
 \Phi_5(X)=(X^2+\omega X+1)(X^2+\omega^2 X+1).
\]
In this case $e=4$, $N=2$ and $W_{4,5}(Z)=2Z^3$.

The weight enumerators obtained in this way agree with
\eqref{eq:histogram} for all $1549$ pairs $(q,r)$. There are
$6961$ irreducible factors in all, counted separately for each
pair, and $\EW_q(r)$ holds for $1235$ pairs.
\end{remark}

\subsection{Orders with the same prime divisors}

The following two examples illustrate how the weight distribution
depends on the exponents in the prime factorization of $r$.

\begin{example}
Let $q=2$ and let $a,b,e$ be positive integers. By Example~\ref{ex:21}
and \eqref{eq:histogram}, we have
\[
\begin{aligned}
 W_{2,3^a7^b}(Z)
 &=\begin{cases}
 2Z^5,&a=1,\\
 2Z^3+4Z^5,&a\ge2,
 \end{cases}\\
 W_{2,3^a5^b7^e}(Z)
 &=\begin{cases}
 4Z^7,&a=1,\\
 4Z^5+2Z^7+6Z^9,&a\ge2 .
 \end{cases}
\end{aligned}
\]
In fact, $2^6-1=3^2\cdot7$ and
$2^{12}-1=3^2\cdot5\cdot7\cdot13$. Thus the reduced orders in
the first case are $21$ and $63$, and those in the second case are
$105$ and $315$, according as $a=1$ or $a\ge2$.

When $r=105$, the four irreducible factors of $\Phi_{105}(X)$ have
distinct supports. Omitting the exponents $0$ and $12$, these
supports are $\{2,3,5,6,8\}$, $\{1,3,4,5,9\}$ and their images
under $j\mapsto12-j$. Here $[G:H]=2$, and the common Hamming
weight is $7$.
\end{example}

\begin{example}
Let $q=3$ and $r=2^i5^a$, where $i\ge0$ and $a\ge1$. Then $d=4$
and $c=2^{\min\{i,4\}}5$. It follows that
\[
\begin{array}{c|ccccc}
i&0&1&2&3&\ge4\\ \hline
m&5&5&10&20&40\\
W_{3,r}(Z)&Z^5&Z^5&2Z^4&4Z^4&4Z^3+4Z^5
\end{array}
\]
Furthermore, since $\ord_{11}(3)=5$ and $3^5-1=2\cdot11^2$,
we have $m=11$ for $r=11$ and $m=121$ for $r=11^a$ with $a\ge2$.
By Table~\ref{tab:small}, $\EW_3(11^a)$ holds if and only if $a=1$,
although the irreducible factors of $\Phi_{11}(X)$ and $\Phi_{121}(X)$
have the same degree.
\end{example}

\subsection{Prime values of the reduced projective order}

\begin{example}
Let $q=2$ and let $a_j$ be as in \eqref{eq:lift}. If $m=17$, then
$a_1=3$ and $a_3=5$ in $\Z/8\Z$. If $m=23$, then $a_0=12$ and
$a_j=7$ for $1\le j<23$ in $\Z/16\Z$. Since
$v_{17}(2^8-1)=v_{23}(2^{11}-1)=1$, it follows from
\eqref{eq:prime-test} and Corollary~\ref{cor:box} that
$\EW_2(17^a)$ fails for every $a\ge1$, whereas all the irreducible
polynomials of order $23^a$ have Hamming weight $7$.

Similarly, if $q=5$ and $m=29$, then $a_0=24$ and $a_j=13$ for
$1\le j<29$ in $\Z/25\Z$. Here $\ord_{29}(5)=14$ and
$v_{29}(5^{14}-1)=1$. Thus
\[
 \mathcal R_5(29)=\{2^i29^a:0\le i\le2,\ a\ge1\},
\]
and the common Hamming weight is $13$ for each of these orders.
\end{example}

\begin{example}
Let $q=5$ and $r=4\cdot11^a$, where $a\ge1$. Since
$\ord_{11^a}(5)=5\cdot11^{a-1}$ is odd, $5$ and $-1$ generate
$(\Z/11^a\Z)^\times$, while they generate a subgroup of index $2$
in $(\Z/r\Z)^\times$. Multiplying a primitive $r$th root of unity
by $-1$ adds $r/2$ to its exponent and interchanges the two units
modulo $r$ lying above each unit modulo $11^a$. Consequently,
Frobenius, inversion and multiplication by $-1$ act transitively
on the primitive $r$th roots of unity. In this case $m=11$, and
Table~\ref{tab:continuation} gives the common Hamming weight $6$.
\end{example}

\section{Sparse multiples and adjoining a prime to the root order}\label{sec:sparse}

In this section, we study the weights of the irreducible factors of
$\Phi_{c\ell}$ over $\F_q$, where $\ell$ is a prime not dividing $qc$.
We first give an interpretation of the parameter $m$ in
Theorem~\ref{thm:classification} in terms of sparse multiples.

Let $F\in\F_q[X]$ be a nonconstant polynomial with $F(0)\ne0$.
For an integer $k\ge2$, denote by $L_{\le k}(F)$ the least degree of a
nonzero multiple of $F$ of weight at most $k$. That is,
\[
  L_{\le k}(F)=\min\{\deg P:0\ne P\in\F_q[X],\ F\mid P,\ \wt P\le k\}.
\]
Since the class of $X$ is a unit in the finite ring $\F_q[X]/(F)$,
some binomial $X^j-1$ with $j>0$ is divisible by $F$. Hence
$L_{\le k}(F)$ is well defined. Let $F$ be a monic irreducible
polynomial of order $r$. With the notation of
Theorem~\ref{thm:classification}, write $F=G(X^h)$, where $G$ is
an irreducible factor of $\Phi_c$ of degree $d$. Then
\begin{equation}\label{eq:sparse-lift}
  L_{\le k}(F)=hL_{\le k}(G),\qquad
  L_{\le 2}(G)=m,\qquad
  \wt F=\min\{k\ge2:L_{\le k}(G)=d\}.
\end{equation}
To prove the first equality, write $P=\sum_{i=0}^{h-1}X^iP_i(X^h)$.
Then $F\mid P$ if and only if $G\mid P_i$ for $0\le i<h$.
If $0<\wt P\le k$ and $F\mid P$, we may choose $i$ such that $P_i\ne0$.
It follows that $\wt P_i\le k$ and $\deg P\ge h\deg P_i\ge hL_{\le k}(G)$.
Conversely, if $P$ attains the minimum for $G$, then $P(X^h)$ is a
multiple of $F$ of the same weight as $P$. For the second equality,
let $\gamma$ be a root of $G$. Since $G(0)\ne0$, we may cancel any
common power of $X$ in a binomial multiple of $G$. Thus $L_{\le2}(G)$
is the least positive integer $j$ such that $\gamma^j\in\F_q^\times$,
which is $c/\gcd(c,q-1)=m$. The last equality follows from
$\wt F=\wt G$ and the fact that every multiple of $G$ of degree $d$
is a nonzero scalar multiple of $G$.

\subsection{A quotient formula}

For the rest of this section, let $c$ be any positive integer relatively
prime to $q$ and let $\beta$ be a primitive $c$-th root of unity.
Put $e=\ord_c(q)$. Denote by $A$ and $B_t$ the monic minimal polynomials
of $\beta$ and $\beta^t$ over $\F_q$, respectively, where $t\in\Z$.
We have $B_1=A$, and $B_t$ is independent of the choice of the root
$\beta$ of $A$. We shall consider primes $\ell$ satisfying
\begin{equation}\label{eq:adjoin-prime}
 \ell\nmid qc,\qquad \ord_\ell(q)=\ell-1,\qquad \gcd(e,\ell-1)=1 .
\end{equation}

\begin{proposition}\label{prop:sparse-quotient}
Let $\ell$ be a prime satisfying \eqref{eq:adjoin-prime}. As $A$
runs through the monic irreducible factors of $\Phi_c$ over $\F_q$,
the polynomials
\[
 F_A(X)=\frac{B_\ell(X^\ell)}{A(X)}
\]
run through the monic irreducible factors of $\Phi_{c\ell}$ over
$\F_q$ without repetition. Moreover, every multiple of $F_A$ of weight
less than $\ell$ is divisible by $B_\ell(X^\ell)$. In particular,
\[
 L_{\le k}(F_A)=\ell L_{\le k}(B_\ell) \qquad(2\le k<\ell).
\]
\end{proposition}

\begin{proof}
Let $\zeta$ be a primitive $\ell$-th root of unity. Since $\ell\nmid c$,
the roots of $B_\ell(X^\ell)$ are $\beta^{q^i}\zeta^j$, where
$0\le i<e$ and $0\le j<\ell$. The roots with $j=0$ are precisely
the roots of $A$. By \eqref{eq:adjoin-prime} and the Chinese remainder
theorem, the other $e(\ell-1)$ roots are the conjugates of $\beta\zeta$
over $\F_q$. Hence $F_A$ is irreducible of order $c\ell$. Every
primitive $c\ell$-th root of unity can be written uniquely as the
product of a primitive $c$-th root and a primitive $\ell$-th root.
This proves the first assertion.

Let $P=\sum_{i=0}^{\ell-1}X^iP_i(X^\ell)$ be a multiple of $F_A$ of
weight less than $\ell$. Substituting $\beta\zeta$ for $X$, we get
$\sum_{i=0}^{\ell-1}\beta^iP_i(\beta^\ell)\zeta^i=0$.
By \eqref{eq:adjoin-prime}, $\ord_\ell(q^e)=\ell-1$. Thus the minimal
polynomial of $\zeta$ over $\F_q(\beta)$ is $1+X+\cdots+X^{\ell-1}$.
It follows that the elements $\beta^iP_i(\beta^\ell)$ are all equal.
Since $\wt P<\ell$, at least one $P_i$ is zero. Hence $B_\ell\mid P_i$
for every $i$, and consequently $B_\ell(X^\ell)\mid P$. The assertion
on $L_{\le k}(F_A)$ now follows by the same argument as in the proof
of the first equality in \eqref{eq:sparse-lift}.
\end{proof}

\begin{remark}
The last equality in Proposition~\ref{prop:sparse-quotient} admits
the following generalization. Let $b>1$ be a composite integer such that
$\gcd(b,qc)=\gcd(\ord_b(q),e)=1$, and let $\xi$ be a primitive $b$-th
root of unity. Denote by $\Delta$ the least weight of a nonzero
polynomial over $\F_q$ of degree less than $b$ which vanishes at $\xi$.
If $M$ is the minimal polynomial of $\beta\xi$ over $\F_q$, then
$L_{\le k}(M)=bL_{\le k}(B_b)$ for $2\le k<\Delta$.
Indeed, $\F_q(\xi)$ and $\F_q(\beta)$ are linearly disjoint over $\F_q$.
Hence any set of fewer than $\Delta$ elements of
$\{1,\xi,\ldots,\xi^{b-1}\}$ is linearly independent over $\F_q(\beta)$.
Writing $P=\sum_{i=0}^{b-1}X^iP_i(X^b)$ and using $P(\beta\xi)=0$,
we obtain $B_b\mid P_i$ for every $i$ whenever $\wt P<\Delta$.
The result follows as above.
\end{remark}

\subsection{Affine dependence on a residue class}

We now consider the weight of the quotient in
Proposition~\ref{prop:sparse-quotient}. Put $M=c/\gcd(c,q-1)$ and
assume that $M>1$. Let $t$ be an integer with $\gcd(t,M)=1$.
Since $\beta^M\in\F_q^\times$, writing $1=it+jM$ with $i,j\in\Z$
gives $\beta=(\beta^t)^i(\beta^M)^j$. Thus
$\F_q(\beta^t)=\F_q(\beta)$.
In particular, $\deg B_t=\deg A=e$. For $t>0$, put
\[
 Q_{A,t}(X)=B_t(X^t)/A(X),\qquad w_A(t)=\wt Q_{A,t}.
\]
Since $B_t(\beta^t)=0$, we have $Q_{A,t}\in\F_q[X]$. The following
theorem shows that $w_A(t)$ is an affine function of $t$ on each
reduced residue class modulo $M$.

\begin{theorem}\label{thm:affine-weights}
Let $1\le a<M$ with $\gcd(a,M)=1$ and put $S_A(a)=w_A(M+a)-w_A(a)$.
For any nonnegative integer $u$ such that $uM\pm a>0$, we have
\[
   w_A(uM\pm a)=u S_A(a)\pm w_A(a).
\]
If $M=(q^e-1)/(q-1)$, then $S_A(a)=e q^{e-1}$ for every $A$ and $a$.
\end{theorem}

\begin{proof}
Write $B_t(X)=\sum_{i=0}^e b_{i,t}X^i$ and denote by
$\operatorname{Tr}$ the trace from $\F_{q^e}$ to $\F_q$.
For $0\le j<e$ and $v,t\in\Z$ with $\gcd(t,M)=1$, let
\[
 z_{j,t}(v)=-\operatorname{Tr}\left(
  \frac{\beta^{-1-v}}{A'(\beta)}
  \sum_{i=0}^{j} b_{i,t}\beta^{(i-j)t}\right).
\]
By the partial fraction decomposition of $1/A(X)$, we have
$[X^n](1/A)=-\operatorname{Tr}(\beta^{-1-n}/A'(\beta))$ for $n\ge0$.
For $t>0$ and $0\le v<t$, it follows by multiplying $1/A(X)$ by
$B_t(X^t)$ that the coefficient of $X^{jt+v}$ in $Q_{A,t}$ is
$z_{j,t}(v)$. Since $\deg Q_{A,t}=e(t-1)$, these $e$ blocks of
$t$ coefficients account for all the terms of $Q_{A,t}$.

Let $\lambda=\beta^M\in\F_q^\times$. From
$B_{t+M}(X)=\lambda^e B_t(X/\lambda)$ and the definition of
$z_{j,t}(v)$, we obtain
\[
 z_{j,t}(v+M)=\lambda^{-1}z_{j,t}(v),\qquad
 z_{j,t+M}(v)=\lambda^{e-j}z_{j,t}(v).
\]
Hence $z_{j,t}(v)$ vanishes if and only if $z_{j,t+M}(v)$ vanishes,
and the same holds for $z_{j,t}(v+M)$. For $t>0$, it follows that
$w_A(t+M)-w_A(t)=\sum_{j=0}^{e-1}\#\{0\le v<M:z_{j,t}(v)\ne0\}$.
This sum depends only on $t$ modulo $M$. Taking $t\equiv a\pmod M$
and applying the equality repeatedly, we get
$w_A(uM+a)=uS_A(a)+w_A(a)$.

To determine $w_A(uM-a)$, we use the relation
$B_{-t}(X)=X^e B_t(1/X)/b_{0,t}$. Substituting
$b_{i,-t}=b_{e-i,t}/b_{0,t}$ in the definition of $z_{j,-t}(v)$
and using $\sum_{i=0}^e b_{i,t}\beta^{it}=0$, we obtain
\[
 z_{j,-t}(v)=-b_{0,t}^{-1}z_{e-1-j,t}(v+t).
\]
Thus $S_A(M-a)=S_A(a)$. Moreover, as $v$ runs from $0$ to $M-a-1$,
the nonzero values of $z_{j,M-a}(v)$ correspond to the nonzero values
of $z_{e-1-j,a}(v+a)$, where $a\le v+a<M$. Summing over $j$ gives
$w_A(M-a)=S_A(a)-w_A(a)$. The formula for $w_A(uM-a)$ follows by
writing $uM-a=(u-1)M+(M-a)$.

Finally, assume that $M=(q^e-1)/(q-1)$. For each $0\le j<e$, we have
$\sum_{i=0}^j b_{i,t}\beta^{it}\ne0$, since $b_{0,t}\ne0$ and
$\beta^t$ has degree $e$ over $\F_q$. By the nondegeneracy of the
trace pairing, $z_{j,t}(v)$ is the value of a nonzero $\F_q$-linear
functional at $\beta^{-v}$. As $v$ runs from $0$ to $M-1$, the
elements $\beta^{-v}$ form a complete set of representatives of
$\F_{q^e}^{\times}/\F_q^\times$. The kernel of the functional has
$q^{e-1}$ elements. Hence exactly $(q^e-q^{e-1})/(q-1)=q^{e-1}$
of the representatives give nonzero values. Summing over $j$, we
obtain $S_A(a)=e q^{e-1}$.
\end{proof}

By Proposition~\ref{prop:sparse-quotient} and
Theorem~\ref{thm:affine-weights}, for primes $\ell=uM+a$ satisfying
\eqref{eq:adjoin-prime}, the condition $\EW_q(c\ell)$ is equivalent to
the equality of the values $uS_A(a)+w_A(a)$ as $A$ runs through the
monic irreducible factors of $\Phi_c$. If two slopes are distinct,
there is at most one possible value of $u$. If the slopes are all
equal, it suffices to compare the weights $w_A(a)$. In particular,
the latter case always occurs when $M=(q^e-1)/(q-1)$.

\subsection{The binary orders \texorpdfstring{$31\ell$}{31 times a prime}}

As an application, we determine the primes $\ell$ satisfying
\eqref{eq:adjoin-prime} for which the irreducible factors of
$\Phi_{31\ell}$ over $\F_2$ have the same weight.

\begin{theorem}\label{thm:31}
Let $\ell\nmid62$ be a prime such that $\ord_\ell(2)=\ell-1$ and
$5\nmid\ell-1$. Then
\[
 \EW_2(31\ell)\quad\Longleftrightarrow\quad
 \ell\equiv\pm1,\ \pm4,\ \pm5,\ \pm10\pmod {31}.
\]
For $\ell=31u\pm a$ with $a=1,4,5,10$, the common weights are
$80u\pm1$, $80u\pm9$, $80u\pm11$, $80u\pm27$, respectively,
with the sign used for $\ell$.
\end{theorem}

\begin{proof}
Since $\ord_{31}(2)=5$, we have $e=5$ and $M=31=2^5-1$.
By Theorem~\ref{thm:affine-weights}, $S_A(a)=80$ for every $A$ and
$a$. To compute $w_A(a)$, we denote a binary polynomial by listing
the exponents of its nonzero terms. For instance, $035$ stands for
$1+X^3+X^5$. The six monic irreducible factors of $\Phi_{31}$ are
$A_1=035$, $A_2=01235$, $A_3=01245$ and their reciprocals. This
factorization follows by direct multiplication, since every
irreducible factor of $\Phi_{31}$ has degree five.

Replacing $\beta$ by $\beta^{-1}$ replaces $Q_{A,a}$ by its reciprocal
and hence preserves its weight. By the two formulas for $uM\pm a$
in Theorem~\ref{thm:affine-weights}, it suffices to compute
$w_{A_i}(a)$ for $1\le i\le3$ and $1\le a\le15$. For each $i$ and
$a$, we divide $B(X^a)$ by $A_i(X)$, where $B$ runs through the six
irreducible factors of $\Phi_{31}$. Since $\beta^a$ has order $31$,
exactly one of the six remainders is zero. The corresponding quotient
has weight $w_{A_i}(a)$. The degrees of the dividends are at most
$75$, and the results are given below.
\[
\begin{array}{c|rrr@{\qquad}c|rrr}
\toprule
a & A_1&A_2&A_3 & a&A_1&A_2&A_3\\ \midrule
1&1&1&1 &9&19&25&23\\
2&3&5&5 &10&27&27&27\\
3&5&5&7 &11&27&29&33\\
4&9&9&9 &12&31&29&31\\
5&11&11&11 &13&35&33&33\\
6&13&15&15 &14&35&33&37\\
7&19&17&17 &15&39&35&39\\
8&21&19&21 &&&&\\ \bottomrule
\end{array}
\]
The three weights are equal precisely for $a=1,4,5,10$. The result
now follows from Proposition~\ref{prop:sparse-quotient} and
Theorem~\ref{thm:affine-weights}.
\end{proof}

For example, $67=2\cdot31+5$ satisfies the hypotheses of
Theorem~\ref{thm:31}. Hence $\Phi_{31\cdot67}$ has six irreducible
factors of degree $330$ and weight $171$ over $\F_2$.

Let $\ell$ be as in Theorem~\ref{thm:31}. If $\ell\ne5$ and
$v_\ell(2^{\ell-1}-1)=1$, then $v_\ell(2^{5(\ell-1)}-1)=1$.
By Theorem~\ref{thm:classification}, the criterion and common
weights in Theorem~\ref{thm:31} remain valid for $31\ell^b$ with
$b\ge1$. If, in addition, $\ell\not\equiv1\pmod{31}$, then
$v_{31}(2^{5(\ell-1)}-1)=1$, so that $31$ may also be replaced by
any positive power of $31$. These conclusions do not require the
existence of infinitely many primes satisfying the hypotheses.

We conclude this section by considering $\ell=5$. In this case,
all six factors have weight $11$, and $L_{\le3}(F_A)$ takes three
distinct values. With the same notation for binary polynomials as
above, we obtain
\[
\begin{array}{ccccr}
\toprule
 A & B_5 & \wt F_A & \text{trinomial for }B_5
 & L_{\le3}(F_A)\\ \midrule
 035&01345&11&057&35\\
 01235&025&11&025&25\\
 01245&01235&11&038&40\\
\bottomrule
\end{array}
\]
The fourth column gives a trinomial multiple of $B_5$ of least
degree. To verify it, one need only reduce $1+X^j+X^i$ modulo $B_5$
for $0<j<i\le8$. Since $L_{\le2}(B_5)=31$, the last column follows
from Proposition~\ref{prop:sparse-quotient}. Each value occurs twice
by reciprocity.

Since $v_5(2^{20}-1)=2$ and $v_{31}(2^{20}-1)=1$,
Theorem~\ref{thm:classification} reduces the determination of the
weight distribution for $5^a31^b$, $a,b\ge1$, to the two orders
$155$ and $775$. We have
\[
 W_{2,5^a31^b}(Z)=
 \begin{cases}
 6Z^{11},&a=1,\\
 4Z^9+10Z^{11}+8Z^{13}+8Z^{15},&a\ge2.
 \end{cases}
\]
For $a=1$, it also follows from \eqref{eq:sparse-lift} that the
three values of $L_{\le3}$ in the last column are multiplied by
$31^{b-1}$.

It remains to verify the weight distribution for the order $775$.
Let $C$ be the binary polynomial with support
$\{0,3,4,5,6,7,8,10,13,14,20\}$. Direct computation gives
$X^{775}\equiv1\bmod C$ and $\gcd(C,X^j-1)=1$ for $j=25,155$.
Since every proper divisor of $775$ divides $25$ or $155$, each
root of $C$ has order $775$. Thus $C$ is irreducible, as
$\ord_{775}(2)=20=\deg C$. Put $x=X\bmod C$. The following table
lists representatives $i$ of the cosets of $\langle2,-1\rangle$
in $(\Z/775\Z)^\times$, grouped according to the weight of
$\prod_{j=0}^{19}(T-x^{i2^j})$.
\[
\begin{array}{c|l}
\text{weight}& i\\ \hline
9&13,83\\
11&1,3,17,19,37\\
13&11,27,29,69\\
15&9,23,33,41
\end{array}
\]
Since $\ord_{31}(2)=5$ is odd, $-1$ is not a power of $2$ modulo
$775$. Hence each representative gives two distinct reciprocal
factors of the same weight. Counting the factors in each row gives
the asserted weight distribution.

\section{Lower bounds for the number of weights}\label{sec:dist}

In this section, we estimate the number $\nu_q(r)$ of distinct Hamming
weights of the monic irreducible factors of $\Phi_r$ over $\F_q$.
Let $r$ be a positive integer coprime to $q$, and let $N$
and $m_0$ be as in Section~\ref{sec:prelim}. Put
\[
 K_-=\frac{L_N}{m_0},\qquad
 \mathcal L(N)=\log(2+\omega(N)).
\]
Since $m_0$ is the projective order of a primitive $r$th root of
unity in $\F_{q^N}$, we have $m_0\mid L_N$. When $N=2s$ and
$m_0\mid q^s+1$, we can also estimate $\nu_q(r)$ by counting
irreducible polynomials of degree $s$.

\begin{theorem}\label{thm:upper}
Let $q$ be fixed. For $N>1$, we have
\begin{equation}\label{eq:single-weight}
 \max_k I_q(N,k)\ll_q q^N N^{-3/2}.
\end{equation}
For every positive integer $r$ coprime to $q$, we have
\begin{equation}\label{eq:many-minus}
 \nu_q(r)\gg_q \frac{\varphi(m_0)\sqrt N}{L_N}
          \gg_q \frac{\sqrt N}{K_-\mathcal L(N)}.
\end{equation}
Suppose that $N=2s$ and $m_0\mid q^s+1$. Let $K_+=(q^s+1)/m_0$.
Then
\begin{equation}\label{eq:many-plus}
 \nu_q(r)\gg_q\frac{\varphi(m_0)\sqrt s}{q^s}
          \gg_q\frac{\sqrt s}{K_+\mathcal L(2s)}.
\end{equation}
The estimates \eqref{eq:many-minus} and \eqref{eq:many-plus} remain
valid if $(r,N,m_0)$ is replaced by $(c,d,m)$ as in
Theorem~\ref{thm:classification}.
\end{theorem}

Car and Mauduit~\cite{CarMauduit} studied the local distribution of
the Hamming weights of monic irreducible polynomials of a given degree.
The estimate \eqref{eq:single-weight} follows from
Theorem~\ref{thm:local} in Appendix~\ref{app:local}.
In Appendix~\ref{app:sieve} we give a direct proof of
\eqref{eq:single-weight} by the Selberg sieve. The same method gives
an estimate for the number of nonzero coefficients in the Dickson
basis, which we shall use in the proof of \eqref{eq:many-plus}.

\subsection{An estimate for Euler's function}

To prove Theorem~\ref{thm:upper}, we first estimate
$m_0/\varphi(m_0)$ by using the divisibility $m_0\mid q^N-1$.

\begin{lemma}\label{lem:totient}
Let $D$ be a positive integer. Then
\begin{equation}\label{eq:totient}
 \frac{q^D-1}{\varphi(q^D-1)}\ll_q\log(2+\omega(D)).
\end{equation}
The order of magnitude in \eqref{eq:totient} is attained for
infinitely many positive integers $D$.
\end{lemma}

\begin{proof}
We first observe that for $x\ge2$,
\[
 \sum_{\ell\le x}\frac{\log\ell}{\ell-1}\le4\log x,\qquad
 \prod_{\ell\le x}(1-1/\ell)^{-1}\le e^4(1+\log x),
\]
where $\ell$ runs through the primes. The first inequality follows
from $\lfloor x/\ell\rfloor\ge x/(2\ell)$ and
$\sum_{\ell\le x}\lfloor x/\ell\rfloor\log\ell
\le\log(\lfloor x\rfloor!)\le x\log x$.
Let $\sigma=1+1/\log x$. For $1\le u\le\sigma$, the absolute value
of the logarithmic derivative of $\prod_{\ell\le x}(1-\ell^{-u})^{-1}$
is at most $4\log x$ by the first inequality. Integrating from $1$
to $\sigma$ and using $\sum_{n\ge1}n^{-\sigma}\le1+\log x$, we obtain
the second inequality.

Let $R=\omega(D)$ and $Y=(2+R)^4$. It follows that the product of
$(1-1/\ell)^{-1}$ over the prime divisors $\ell\le Y$ of $q^D-1$
is $O(\log(2+R))$. To estimate the contribution of the remaining
prime divisors, let $x=2^jY$, where $j$ is a nonnegative integer.
Consider the primes $\ell\in(x,2x]$ dividing $q^D-1$.
If $\ord_\ell(q)\le x^{1/3}$, then $\ell$ divides
$\prod_{i\le x^{1/3}}(q^i-1)$. Taking logarithms, we see that the
number of such primes is $O_q(x^{2/3}/\log x)$.

If $\ord_\ell(q)>x^{1/3}$, then $\log\gcd(\ell-1,D)>(\log x)/3$,
since $\ord_\ell(q)\mid\gcd(\ell-1,D)$. Let $\pi(y;a,1)$ denote
the number of primes not exceeding $y$ which are congruent to
$1\bmod a$. We have
\begin{align*}
 \sum_{\ell\le2x}\log\gcd(\ell-1,D)
 &=\sum_{v^i\mid D,\,i\ge1}(\log v)\,\pi(2x;v^i,1)\\
 &\ll \frac{x\log(2+R)}{\log x}+R\sqrt x\log x ,
\end{align*}
where $v$ runs through the primes. Indeed, for $v^i\le\sqrt x$,
the Brun--Titchmarsh inequality~\cite{MV} gives
$\pi(2x;v^i,1)\ll x/(\varphi(v^i)\log x)$. Moreover,
\[
 \sum_{v^i\mid D,\,i\ge1}\frac{\log v}{\varphi(v^i)}
 \ll\sum_{v\mid D}\frac{\log v}{v}\ll\log(2+R).
\]
To obtain the last inequality, we apply the first estimate of the
proof to the primes $v\le R+2$. For $v>R+2$, there are at most $R$
terms, each of which is at most $\log(R+2)/(R+2)$.
For $\sqrt x<v^i\le2x$, we use $\pi(2x;v^i,1)\le2x/v^i$ and sum a
geometric series for each prime divisor $v$ of $D$.

Combining the two cases, we obtain
\[
 \sum_{\substack{x<\ell\le2x\\ \ell\mid q^D-1}}\frac1\ell
 \ll_q\frac{x^{-1/3}}{\log x}
   +\frac{\log(2+R)}{(\log x)^2}+\frac{R}{\sqrt x}.
\]
Since $Y=(2+R)^4$, the sum of the right-hand side over $j\ge0$ is
$O_q(1)$. Hence the product over the prime divisors $\ell>Y$ is
$O_q(1)$. This proves \eqref{eq:totient}.

Finally, let $D=\operatorname{lcm}(1,\ldots,y)$ for an integer $y\ge2$.
Every prime $\ell\le y$ distinct from $p$ divides $q^D-1$. The
product over these primes is at least
$(1-1/p)\sum_{n\le y}1/n\gg_q\log y$. The last assertion now follows
from $\omega(D)\le y$.
\end{proof}

\begin{proof}[Proof of Theorem~\ref{thm:upper}]
By Theorem~\ref{thm:local}, we have $\max_k P_N(k)\ll_q N^{-1/2}$.
Since $N\Pi_N\le q^N$, this gives \eqref{eq:single-weight}.
An explicit upper bound is given in \eqref{eq:sieve-explicit}.

We first prove \eqref{eq:many-minus}. The assertion is clear for
$N=1$. Suppose that $N>1$. By Lemma~\ref{lem:scalar}, each primitive
$m_0$th root of unity has $q-1$ preimages under the map
$\alpha\mapsto\alpha^{q-1}$, at least one of which is a primitive $r$th root
of unity. These preimages differ by nonzero scalars in $\F_q$.
Consequently, the $(q-1)\varphi(m_0)$ elements $\alpha$ satisfying
$\ord(\alpha^{q-1})=m_0$ all have degree $N$ over $\F_q$, and their
minimal polynomials have precisely the same set of weights as the
monic irreducible factors of $\Phi_r$. It follows that
$\nu_q(r)\max_k I_q(N,k)\ge(q-1)\varphi(m_0)/N$.
The first inequality in \eqref{eq:many-minus} follows from
\eqref{eq:single-weight}.

We next suppose that $N=2s$ and $m_0\mid q^s+1$.
For each of the above elements $\alpha$, let $a=\alpha^{q^s+1}$
and $\beta=\alpha+a/\alpha$. Then $a\in\F_q^\times$ and
$\beta\in\F_{q^s}$. Since $\alpha$ is a root of $X^2-\beta X+a$
and has degree $2s$ over $\F_q$, the degree of $\beta$ over $\F_q$
is $s$. Let $B$ be the minimal polynomial of $\beta$ over $\F_q$.
Then the minimal polynomial of $\alpha$ is $X^sB(X+a/X)$.
Write
\[
 B(T)=D_s(T,a)+\sum_{j=1}^{s-1}b_jD_j(T,a)+b_0 .
\]
By \eqref{eq:dickson}, we have
\[
 \wt\big(X^sB(X+a/X)\big)
   =2+2\#\{1\le j<s:b_j\ne0\}+\mathbf{1}_{\{b_0\ne0\}}.
\]
For fixed $a$ and $b_0$, the weight of $X^sB(X+a/X)$ determines the
number of nonzero coefficients $b_j$ with $1\le j<s$. Applying
Theorem~\ref{thm:dickson} and summing over the $q(q-1)$ choices of
$(a,b_0)$, we see that at most $O_q(q^s s^{-3/2})$ of the minimal
polynomials have any given weight. This estimate also holds for $s=1$.
As there are $(q-1)\varphi(m_0)/(2s)$ distinct minimal polynomials,
we obtain the first inequality in \eqref{eq:many-plus}.

The second inequalities in \eqref{eq:many-minus} and
\eqref{eq:many-plus} follow from Lemma~\ref{lem:totient}, since
$m_0\mid q^N-1$. Finally, Theorem~\ref{thm:classification} gives
$W_{q,r}(Z)=W_{q,c}(Z)$, so the same estimates apply to the reduced
parameters.
\end{proof}

\subsection{Finiteness and congruence classes}

Let $\kappa=(q^N-1)/r$. Since
$K_-=\kappa\gcd(r,q-1)/(q-1)\le\kappa$ and
$\varphi(r)\le(q-1)\varphi(m_0)$, we obtain
\[
 \nu_q(r)\gg_q\frac{\varphi(r)\sqrt N}{q^N}
 \gg_q\frac{\sqrt N}{\kappa\mathcal L(N)}.
\]
In particular, $\nu_q(q^N-1)$ tends to infinity as $N$ tends to
infinity. For $r=q^s+1$, we have $\ord_{q^s+1}(q)=2s$ and
$K_+\le2$. Hence \eqref{eq:many-plus} implies that $\nu_q(q^s+1)$
also tends to infinity as $s$ tends to infinity, although in this
case $\kappa=q^s-1$.

\begin{corollary}\label{cor:effective}
Let $q$ and $B\ge1$ be fixed. There are only finitely many positive
integers $r$ for which $\EW_q(r)$ holds and $K_-\le B$. The same
assertion holds with $K_+\le B$ if $N=2s$ and $m_0\mid q^s+1$.
In either case an upper bound for $N$ can be computed explicitly.
If the conditions are imposed on the reduced parameters, the
finiteness assertion applies to $c$. Each such $c$ may give rise to
infinitely many orders $r$.
\end{corollary}

\begin{proof}
We give an explicit procedure for finding an upper bound for $N$.
Let $C_q$ be as in Appendix~\ref{app:sieve} and put
\[
 U(t)=\frac{108q}{t\sqrt{(q-1)t}}
       +C_q(t+1)^4\,2^{3-\sqrt{t/2}}\qquad(t\ge1).
\]
By \eqref{eq:sieve-explicit}, there are at most $q^N U(N)$ monic
irreducible polynomials of degree $N$ and given weight. For $s>1$
and fixed $a,b_0$, the corresponding bound in the Dickson basis is
$q^{s-1}U(s-1)$, since $J\ge(s-1)/108$ in the proof of
Theorem~\ref{thm:dickson}. If $\EW_q(r)$ holds, the counting
argument in the proof of Theorem~\ref{thm:upper} therefore yields,
in the respective cases,
\[
 \frac{(q-1)\varphi(m_0)}{q^N}\le N U(N),
 \qquad
 \frac{\varphi(m_0)}{q^s}\le 2s U(s-1).
\]

Let $x=2N\log_2 q$. By the first product estimate in the proof of
Lemma~\ref{lem:totient}, we have $m_0/\varphi(m_0)\le e^5(1+\log x)$.
Indeed, the contribution of the prime divisors of $m_0$ exceeding $x$
to the logarithm of this quotient is at most $2(\log_2 m_0)/x\le1$.
Starting with $T=1024$, we double $T$ until
\[
 4e^5 B\big(1+\log(8T\log_2 q)\big)T U(T)<1.
\]
By logarithmic differentiation, both summands on the left decrease
to zero for $T\ge1024$. If $K_-\le B$, the first necessary condition
has left-hand side at least $1/(2B e^5(1+\log x))$, whence $N<T$.
If $K_+\le B$, the left-hand side of the second necessary condition
is at least $1/(B e^5(1+\log x))$. Since $2s\le4(s-1)$ for $s>1$,
we obtain $s-1<T$. For each of the remaining degrees $N$, it
suffices to consider the divisors of $q^N-1$.
\end{proof}

We now apply the two lower bounds in Theorem~\ref{thm:upper} to
orders in a prescribed congruence class.

\begin{corollary}\label{cor:nonperiodic}
Let $K$ and $r_0$ be positive integers with $p\nmid r_0$. Then
$\nu_q(r)$ is unbounded as $r$ ranges over the positive integers
prime to $q$ satisfying $r\equiv r_0\bmod K$.
If $r_0\mid q^B+1$ for some $B\ge1$, the assertion remains true
under the additional conditions that $N=\ord_r(q)$ is even and
$r\mid q^{N/2}+1$. In particular, the set of equal-weight orders
over $\F_q$ is not eventually periodic.
\end{corollary}

\begin{proof}
Write $K=p^a K'$ with $p\nmid K'$. Choose a positive integer $B$
such that $r_0K'\mid q^B-1$ and $p^a\mid q^B$. For any positive
integer $t\equiv1\bmod K'$, let
\[
 r_t=r_0\frac{q^{Bt}-1}{q^B-1}.
\]
The geometric sum $(q^{Bt}-1)/(q^B-1)$ is congruent to $1$ modulo
$p^a$ and to $t$ modulo $K'$. Hence $r_t\equiv r_0\bmod K$.
For $t>2$ we have $r_t>q^{Bt/2}$. Since $r_t\mid q^{Bt}-1$,
it follows that $\ord_{r_t}(q)=Bt$. The index
$\kappa=(q^B-1)/r_0$ is independent of $t$.

Now suppose that $r_0\mid q^B+1$. Replacing $B$ by an odd multiple
if necessary, we may assume that $p^a\mid q^B$.
Let $e$ be the order of $-q^B$ modulo $K'$, with $e=1$ if $K'=1$.
For any positive integer $t\equiv1\bmod 2K'e$, let
\[
 r_t=r_0\frac{q^{Bt}+1}{q^B+1}
     =r_0\sum_{j=0}^{t-1}(-q^B)^j .
\]
The sum is congruent to $1$ modulo $p^a$. Its last $t-1$ terms
form a multiple of $K'$ complete periods modulo $K'$, so that
$r_t\equiv r_0\bmod K$. For sufficiently large $t$, we have
$r_t>q^{2Bt/3}$ and $q^{Bt}\equiv-1\bmod r_t$.
Every proper divisor of $2Bt$ distinct from $Bt$ is at most $2Bt/3$.
Thus $\ord_{r_t}(q)=2Bt$ and $K_+\le(q-1)(q^B+1)/r_0$.
In both cases Theorem~\ref{thm:upper} yields $\nu_q(r_t)\to\infty$
as $t\to\infty$.

Finally, for $q>2$ the powers of any prime divisor of $q-1$ give
infinitely many equal-weight orders. For $q=2$ we may take the
powers of $3$. If the set of equal-weight orders were eventually
periodic with period $K$, some residue class modulo $K$ containing
an equal-weight order would consist entirely of equal-weight orders
from some point on. This contradicts the first assertion.
\end{proof}

\section{Exact root orders and prescribed constant terms}\label{sec:transfer}

In Section~\ref{sec:dist}, we obtained lower bounds for the number of
distinct weights occurring in $\mathcal I_q(r)$. We now consider
which weights occur when the constant term is also prescribed.
Throughout this section, $N=\ord_r(q)>1$, and we use the notation
of Section~\ref{sec:prelim}. Since each polynomial in
$\mathcal I_q(r)$ has exactly $N$ roots, we may count elements of
order $r$ in $\F_{q^N}^\times$. Prescribing the constant term
$(-1)^Na$ amounts to prescribing the norm $a$ of such an element.

\subsection{The joint distribution of the projection and the norm}

By Lemma~\ref{lem:scalar}, the weight of the minimal polynomial of
$\alpha$ depends only on $\alpha^{q-1}$. To determine the effect of
prescribing the constant term, we first determine the possible values
of $\alpha^{q-1}$ for a given value of $\alpha^{L_N}$.

Fix an element $\alpha$ of order $r$ and put
\[
 s=\ord(\alpha^{L_N})=\frac{r}{\gcd(r,L_N)},\qquad
 U_j=(\Z/j\Z)^\times .
\]
As $u$ runs through $U_r$, the norm of $\alpha^u$ runs through all
elements $(\alpha^{L_N})^b$ with $b\in U_s$. The following result
applies both to the projective order $m_0$ and to the reduced
projective order $m=m_0/h$ in \eqref{eq:forward}.

\begin{proposition}\label{prop:joint}
Let $j\in\{m_0,m\}$, $\Delta_j=\gcd(j,s)$ and
$y_j=\alpha^{(q-1)m_0/j}$. If $u$ is chosen uniformly from $U_r$,
then $(y_j^u,(\alpha^{L_N})^u)$ is uniformly distributed on
\[
 \left\{\big(y_j^t,(\alpha^{L_N})^b\big):
      (t,b)\in U_j\times U_s,\quad t\equiv b\pmod{\Delta_j}\right\}.
\]
The weight of the minimal polynomial of $\alpha^u$ depends only on
$t=u\bmod j$. Denote this weight by $w_j(t)$. Then, for
$a=(\alpha^{L_N})^b$ with $b\in U_s$,
\begin{equation}\label{eq:norm-coset}
 Q_{r,a}(k)=\frac{\varphi(\Delta_j)}{\varphi(j)}
    \#\{t\in U_j:t\equiv b\bmod \Delta_j,\ w_j(t)=k\}.
\end{equation}
To determine whether $Q_{r,a}=Q_r$ for every possible norm $a$,
it suffices to compare the distributions in \eqref{eq:norm-coset}
as $b\bmod \Delta_j$ runs through a system of representatives for
$U_{\Delta_j}/\langle p,-1\rangle$.
In particular, $Q_{r,a}=Q_r$ for every such $a$ if
$U_{\Delta_j}=\langle p,-1\rangle$.
\end{proposition}

\begin{proof}
Since $y_j$ has order $j$ and $\alpha^{L_N}$ has order $s$,
a pair indexed by $(t,b)$ occurs if and only if the congruences
$u\equiv t\pmod j$ and $u\equiv b\pmod s$ have a common solution
in $U_r$. By the Chinese remainder theorem, they determine a unique
class in $U_{\lcm(j,s)}$ precisely when $t\equiv b\pmod{\Delta_j}$.
Each such class has $\varphi(r)/\varphi(\lcm(j,s))$ preimages in
$U_r$. This proves the assertion on the joint distribution.

For $j=m_0$ the assertion on the weight follows from
Lemma~\ref{lem:scalar}. For $j=m$, we have $y_m=(\alpha^h)^{q-1}$.
Applying Lemma~\ref{lem:scalar} to the $h$th powers of the roots
and then using Lemma~\ref{lem:power} gives the assertion in this
case as well. More explicitly, $w_m(t)=2+i$, where $i$ is the
unique integer satisfying $0\le i<d$ and $R_m^*(y_m^t)=(y_m^t)^i$.
For fixed $b$, precisely $\varphi(j)/\varphi(\Delta_j)$ elements of
$U_j$ are congruent to $b$ modulo $\Delta_j$. This proves
\eqref{eq:norm-coset}.

Replacing a root by its $p$th power raises each coefficient of its
minimal polynomial to the $p$th power. Replacing a root by its
inverse gives the monic reciprocal polynomial. Consequently,
$w_j(pt)=w_j(-t)=w_j(t)$. It follows from \eqref{eq:norm-coset}
that $Q_{r,a}$ depends only on the coset of $b\bmod \Delta_j$ in
$U_{\Delta_j}/\langle p,-1\rangle$. The last assertion follows since
$Q_r$ is the average of $Q_{r,a}$ over all possible norms $a$.
\end{proof}

Since $j\mid L_N$ and $s\mid q-1$, we have
$\Delta_j\mid\gcd(L_N,q-1)=\gcd(N,q-1)$. By
Proposition~\ref{prop:joint}, the projection $y_j^u$ and the norm
$(\alpha^{L_N})^u$ are independent if and only if $\varphi(\Delta_j)=1$.
Thus passing from $m_0$ to $m$ can simplify the determination of
$Q_{r,a}$. For instance, if $q=11$ and $r=25$, then $N=5$,
$m_0=s=5$ and $m=1$. The following example shows that even for
primitive polynomials the weight distribution can depend on the
prescribed norm.

\begin{example}\label{ex:norm}
Let $q=11$, $N=5$ and $r=11^5-1=50\cdot3221$. Then $\Delta_{m_0}=5$
and $\langle p,-1\rangle=\{\pm1\}$ modulo $5$. We compare the
numbers of primitive trinomials with norms $a=2$ and $a=7$, both
of order $10$ in $\F_{11}^\times$.

Let $F=X^5+bX^i-a$, where $1\le i\le4$ and $b\in\F_{11}^\times$.
For $\lambda\in\F_{11}$ with $\lambda^5=1$, the substitution
$X\mapsto X/\lambda$ leaves $a$ unchanged and replaces $b$ by
$\lambda^{-i}b$. For each $i$, this action on $\F_{11}^\times$
has two orbits of size five, represented by $b=1,2$. A reducible
quintic has an irreducible factor of degree one or two. Hence $F$
is irreducible if and only if $\gcd(F,X^{121}-X)=1$. The degrees
of these gcds are given in the following table.
\[
\begin{array}{c|cc|cc|cc|cc}
 i&\multicolumn{2}{c|}{1}&\multicolumn{2}{c|}{2}
   &\multicolumn{2}{c|}{3}&\multicolumn{2}{c}{4}\\
 b&1&2&1&2&1&2&1&2\\ \hline
 a=2&1&1&2&0&1&1&2&2\\
 a=7&1&1&2&4&5&1&2&2
\end{array}
\]
Suppose that $F$ is irreducible and let $\alpha$ be a root of $F$.
We have $L_5=5\cdot3221$, where $3221$ is prime. Since
$\alpha^{L_5}$ has order $10$, the order of $\alpha$ is either
$50$ or $r$. In the
former case, $L_5\equiv5\pmod{50}$ gives $\alpha^5=\alpha^{L_5}=a$.
The minimal polynomial of $\alpha$ would then be $X^5-a$, a
contradiction. Thus each irreducible trinomial under consideration
is primitive. The table gives five such trinomials of norm $2$
and none of norm $7$.
\end{example}

\subsection{Comparison with all irreducible polynomials of the same degree}

We next consider the orders $gL_N$, where $g\mid q-1$. Every
element of order $gL_N$ has degree $N$ over $\F_q$, since
$gL_N>q^{N-1}$, and its norm has order $g$. In particular,
$g=q-1$ gives the primitive polynomials of degree $N$. For numerical results on
the weights of binary primitive polynomials, we refer to \cite{MGG}.
The following
bounds relate the weight distributions for these orders to that of
all irreducible polynomials of degree $N$.

\begin{proposition}\label{prop:transfer}
For every $N>1$,
\begin{equation}\label{eq:transfer}
 d_{\rm TV}(P_N^*,P_N)
 \le 1-\frac{(q-1)\varphi(L_N)}{N\Pi_N}
 \le 1-\frac{\varphi(L_N)}{L_N}.
\end{equation}
If $g\mid q-1$ and $\gcd(L_N,(q-1)/g)=1$, then $Q_{gL_N}=P_N^*$.
For every $g\mid q-1$ and every $a\in\F_q^\times$ of order $g$,
\begin{equation}\label{eq:transfer-cond}
 d_{\rm TV}(Q_{gL_N,a},P_{N,a})
 \le 1-\frac{\varphi(gL_N)}{\varphi(g)L_N}
 =1-\prod_{\substack{\ell\mid L_N\\\ell\nmid g}}(1-1/\ell),
\end{equation}
where $\ell$ runs over primes.
\end{proposition}

\begin{proof}
There are $(q-1)\varphi(L_N)$ elements of projective order $L_N$
in $\F_{q^N}^\times$. By Lemma~\ref{lem:scalar}, they all have
degree $N$ and their minimal polynomials have weight distribution
$P_N^*$. Indeed, both these elements and the primitive elements
project uniformly onto the set of primitive $L_N$th roots of unity.
The same argument applies to the elements of order $gL_N$ whenever
$\gcd(L_N,(q-1)/g)=1$, since their projective order is then $L_N$.

Among the $N\Pi_N$ elements of degree $N$, the proportion of
elements of projective order $L_N$ is
$(q-1)\varphi(L_N)/(N\Pi_N)$. For any set of weights, the difference
between its probabilities under $P_N^*$ and $P_N$ is therefore at
most the complementary proportion. This gives the first inequality
in \eqref{eq:transfer}. The second follows from $N\Pi_N\le q^N-1$.

Now fix $a$ of order $g$. Of the $L_N$ elements of norm $a$,
exactly $\varphi(gL_N)/\varphi(g)$ have order $gL_N$, by the
surjectivity of the reduction map from $U_{gL_N}$ to $U_g$.
All these elements have degree $N$. Thus their proportion can only
increase upon restriction to the elements of degree $N$ and norm
$a$. Applying the preceding argument to this set and using the
product formula for $\varphi$ gives \eqref{eq:transfer-cond}.
\end{proof}

\begin{example}
Let $q=3$ and $N=5$. The possible root orders are $11$, $22$,
$121$ and $242$. By \eqref{eq:histogram},
\[
 W_{3,121}=W_{3,242}=2Z^3+8Z^4+8Z^5+4Z^6,\qquad
 W_{3,11}=W_{3,22}=2Z^5.
\]
The orders $121$ and $242$ account for $44$ of the $48$ monic
irreducible polynomials of degree five. In particular,
$|P_5^*(5)-P_5(5)|=|4/11-5/12|=7/132$, which is less than the
upper bound $1/12$ in \eqref{eq:transfer}.
\end{example}

\subsection{Weights in a central interval}

We now combine Proposition~\ref{prop:transfer} with
Theorem~\ref{thm:local} to determine which weights near $\mu_N$
occur at order $gL_N$. The error in \eqref{eq:transfer} can be
estimated in terms of the least prime divisor of $N$ and the number
of its distinct prime divisors.

\begin{theorem}\label{thm:central}
Fix $q$, $B\ge1$ and $0<\varepsilon<1$. Let $R$ be the least prime
divisor of $N$. If $R>q-1$ and $\omega(N)\le B$, then for every
$g\mid q-1$ and every $a\in\F_q^\times$ of order $g$,
\begin{equation}\label{eq:rough}
 Q_{gL_N,a}=Q_{gL_N}=P_N^*,\qquad
 d_{\rm TV}(P_N^*,P_N)\ll_{q,B}\frac{\log R}{R}.
\end{equation}
For all sufficiently large primes $N$, every admissible weight $k$
satisfying
\begin{equation}\label{eq:prime-interval}
 |k-\mu_N|\le \sigma_N\sqrt{(1-\varepsilon)\log N}
\end{equation}
occurs among the polynomials in $\mathcal I_q(gL_N)$ with constant
term $(-1)^Na$, for each such pair $(g,a)$.

For composite $N$ with $\omega(N)\le B$ and $R\to\infty$, the
number of admissible weights $k$ satisfying
\begin{equation}\label{eq:composite-interval}
 |k-\mu_N|\le \sigma_N\sqrt{2(1-\varepsilon)\log R}
\end{equation}
that fail to occur for a given pair $(g,a)$ is
$O_{q,B}(\sqrt N\log R/R^\varepsilon)=o(\sqrt N)$.
In both cases the number of distinct weights for each pair $(g,a)$
is $\gg_{q,\varepsilon}\sqrt{N\log R}$.
\end{theorem}

\begin{proof}
Since $R>q-1$, we have $\gcd(L_N,q-1)=\gcd(N,q-1)=1$.
The equalities in \eqref{eq:rough} follow from
Propositions~\ref{prop:joint} and~\ref{prop:transfer}.
To prove the estimate, we group the prime divisors $\ell$ of $L_N$
according to $j=\ord_\ell(q)$. Then $j\mid N$ and $j>1$.
For fixed $j$, all the primes in this group divide $q^j-1$ and
are congruent to $1$ modulo $j$. Thus there are at most $j\log_2 q$
such primes and the $i$th smallest is at least $1+ij$. It follows
that
\begin{align*}
 1-\frac{\varphi(L_N)}{L_N}
 &\le \sum_{\ell\mid L_N}\frac1\ell
 \ll_q\sum_{\substack{j\mid N\\j>1}}\frac{\log j}{j}\\
 &\le \prod_{\ell\mid N}(1-1/\ell)^{-1}
             \sum_{\ell\mid N}\frac{\log\ell}{\ell-1}
 \ll_B\frac{\log R}{R}.
\end{align*}
Here the second line is obtained by allowing each prime divisor of
$N$ to occur in $j$ to any nonnegative exponent and summing the
resulting geometric series. The last estimate uses $\omega(N)\le B$
and $\ell\ge R$ for each prime $\ell\mid N$. Together with
\eqref{eq:transfer}, this proves \eqref{eq:rough}.

Suppose first that $N$ is prime. Since $N\Pi_N=q^N-q$, the first
upper bound in \eqref{eq:transfer} reduces to
$1-\varphi(L_N)/(L_N-1)$. Taking $R=N$ and $B=1$ in
\eqref{eq:rough} and applying \eqref{eq:local}, we obtain, uniformly
in admissible $k$,
\[
 Q_{gL_N,a}(k)
 =\frac{b_q}{\sqrt{2\pi}\,\sigma_N}
   \exp\left(-\frac{(k-\mu_N)^2}{2\sigma_N^2}\right)
   +O_q\left(\frac{\log N}{N}\right).
\]
For $k$ satisfying \eqref{eq:prime-interval}, the main term is
$\gg_q N^{-1+\varepsilon/2}$. Hence $Q_{gL_N,a}(k)>0$ for all
sufficiently large primes $N$.

Suppose next that $N$ is composite. For every admissible $k$ in
\eqref{eq:composite-interval}, the main term in \eqref{eq:local}
is $\gg_q R^{-1+\varepsilon}/\sqrt N$. Since $N\ge R^2$, this
lower bound exceeds the error term in \eqref{eq:local} by a factor
tending to infinity. Thus $P_N(k)\gg_q R^{-1+\varepsilon}/\sqrt N$.
Let $A$ be the set of admissible weights in this interval for which
$Q_{gL_N,a}(k)=0$. As $Q_{gL_N,a}(A)=0$, \eqref{eq:rough} gives
\[
 \#A\,\frac{R^{-1+\varepsilon}}{\sqrt N}
 \ll_q P_N(A)\ll_{q,B}\frac{\log R}{R}.
\]
This proves the asserted upper bound for $\#A$. Finally, counting
the admissible integers in the respective intervals gives the lower
bound for the number of distinct weights.
\end{proof}

The estimate \eqref{eq:transfer-cond} also applies when $N$ has a
fixed small prime divisor. In fact, for $N=hP$ with $h$ fixed, the
prime divisors of $L_h$ make no contribution to the product in
\eqref{eq:transfer-cond} if $\rad(L_h)\mid g$. This observation
yields the following consequence.

\begin{corollary}\label{cor:fixed-multiple}
Fix $h\ge1$, $g\mid q-1$ with $\rad(L_h)\mid g$, and
$0<\varepsilon<1$. Let $N=hP$, where $P$ is a sufficiently large
prime. For every $a\in\F_q^\times$ of order $g$, every admissible
weight in \eqref{eq:prime-interval} occurs among the polynomials in
$\mathcal I_q(gL_N)$ with constant term $(-1)^Na$.
In particular, taking $q=3$ and $h=g=2$ gives this conclusion for
primitive polynomials of degree $2P$ over $\F_3$.
\end{corollary}

\begin{proof}
Since $L_N=L_h(q^{hP}-1)/(q^h-1)$ and $\rad(L_h)\mid g$, every
prime $\ell\mid L_N$ with $\ell\nmid g$ divides
$(q^{hP}-1)/(q^h-1)$. If $\ell\mid q^h-1$, then this quotient is
congruent to $P$ modulo $\ell$, which is impossible for $P>q^h-1$.
Consequently, $\ord_\ell(q^h)=P$. As in the proof of
Theorem~\ref{thm:central}, the sum of the reciprocals of these
primes is $O_{q,h}((\log P)/P)$. It follows from
\eqref{eq:transfer-cond} and Corollary~\ref{cor:local-constant}
that the Gaussian estimate for $Q_{gL_N,a}(k)$ in the prime case
holds with error $O_{q,h}((\log N)/N)$. The same lower bound for
the main term on \eqref{eq:prime-interval} proves the result.
\end{proof}

For completeness, when $h>1$ the condition $\rad(L_h)\mid g$ is
equivalent to the three conditions that $h=2$, $q+1$ is a power
of two and $g$ is even. Indeed, suppose that $\rad(L_h)\mid g$.
If an odd prime $j$ divides $h$, then $L_j\mid L_h$, so every
prime divisor of $L_j$ divides $q-1$. Since
$\gcd(L_j,q-1)=\gcd(j,q-1)$, it follows that $L_j$ is a power
of $j$ and $q\equiv1\bmod j$. The binomial expansion gives
$L_j\equiv j\bmod j^2$, contradicting $L_j>j$.
Moreover, $4\mid h$ would imply $q^2+1\mid L_h$. This is impossible
since $q^2+1$ has an odd prime divisor coprime to $q-1$.
Hence $h=2$. The equivalence now follows from $L_2=q+1$ and
$\gcd(q+1,q-1)\mid2$.

\appendix

\section{A sieve estimate for two polynomial bases}\label{app:sieve}

In this appendix, we give a direct proof of the upper bound
\eqref{eq:single-weight} in Theorem~\ref{thm:upper}. For the usual
power basis, this bound also follows from Theorem~\ref{thm:local}.
We shall prove it together with the following result on the number
of nonzero coefficients in the Dickson basis.

\begin{theorem}\label{thm:dickson}
Let $N>1$ and let $w$ be an integer. For $a\in\F_q^\times$ and
$c\in\F_q$, the number of irreducible polynomials over $\F_q$ of
the form
\[
 D_N(X,a)+c+\sum_{j=1}^{N-1} b_jD_j(X,a),
 \qquad \#\{j:b_j\ne0\}=w,
\]
is $O_q(q^{N-1}(N-1)^{-3/2})$, uniformly in $a,c,w$.
\end{theorem}

\subsection{An estimate for the remainder terms}

Let $b=1$ or $2$ and put $R=N+1-b$. We denote by $\mathcal A$ the
set of polynomials $B+\sum_{j=b-1}^{N-1} b_j E_j$ with exactly $w$
nonzero coefficients $b_j\in\F_q$. The polynomials $B$, $E_j$ and
$L$ are given in the following table.
\[
\begin{array}{c|ccc}
 b&B&E_j&L\\ \hline
 1&X^N&X^j&X(X-1)\\
 2&D_N(X,a)+c&D_j(X,a)&(X^2-4a)(X-1-a).
\end{array}
\]
When $b=1$ and $w=k-1$, the set $\mathcal A$ consists of all monic
polynomials of degree $N$ and weight $k$. We may assume that
$0\le w\le R$. Since $E_j$ is monic of degree $j$, we have
$A=\#\mathcal A=\binom Rw(q-1)^w$.

Throughout the proof, the moduli are monic squarefree polynomials
relatively prime to $L$. For such a modulus $M$, let $|M|=q^{\deg M}$
and let $\omega(M)$ denote the number of monic irreducible divisors
of $M$. Put
\[
 \mathcal R_M=\#\{f\in\mathcal A:M\mid f\}-A/|M|,
 \qquad C_q=\prod_{|\pi|<9}\frac{3}{\sqrt{|\pi|}},
\]
where the product is taken over all monic irreducible polynomials
$\pi$ with $|\pi|<9$. We first prove that
\begin{equation}\label{eq:sieve-rem}
 \sum_{\deg M\le R/(4b)}3^{\omega(M)}|\mathcal R_M|
 \ \le\ C_q q^R(R+1)^4\,2^{3-\sqrt{R/b}} .
\end{equation}

Let $\psi$ be a nontrivial additive character of $\F_q$. Every
additive character of $\F_q[X]/(M)$ can be written uniquely as
$\psi\circ\lambda$, where $\lambda$ is an $\F_q$-linear functional
on $\F_q[X]/(M)$. Indeed, every nonzero linear functional is
surjective, so we obtain $|M|$ distinct characters in this way.
By the Chinese remainder theorem, each nonzero $\lambda$ factors
through a unique divisor $F\ne1$ of $M$ such that the induced
functional on $\F_q[X]/(F)$ is nonzero on each field component.
We say that this induced functional is primitive modulo $F$.

For $\theta\in\mathbb R$ and $z\in\F_q$, let
\[
 u_\theta(z)=q^{-1}\left|1+e^{i\theta}\sum_{v\in\F_q^\times}\psi(vz)\right|
 =\begin{cases}
 |1+(q-1)e^{i\theta}|/q,&z=0,\\
 |1-e^{i\theta}|/q,&z\ne0.
 \end{cases}
\]
It follows that $\sum_z u_\theta(z)^2=1$. We use the orthogonality
of the additive characters modulo $M$ to express the condition
$M\mid f$. For each $\lambda$, we sum over the coefficients $b_j$,
giving each nonzero coefficient a factor $e^{i\theta}$. The
coefficient of $e^{iw\theta}$ then gives the sum over $\mathcal A$.
The zero functional contributes $A/|M|$, and the factor
$\psi(\lambda(B))$ has absolute value one. By Fourier inversion,
we obtain
\[
 |\mathcal R_M|\le\frac{q^R}{|M|}\sum_{\substack{F\mid M\\ F\ne1}}\beta(F),
 \quad
 \beta(F)=\int_{-\pi}^{\pi}\sum_{\lambda\ {\rm primitive}\bmod F}
 \ \prod_{j=b-1}^{N-1} u_\theta(\lambda(E_j))\frac{d\theta}{2\pi}.
\]

\subsection{Determination of the modulus and the linear functional}

Let $t=\deg F\ge1$ and $l=bt$. We claim that for each fixed
$v\ge b-1$, the $2l$ consecutive values $z_j=\lambda(E_j)$,
$v\le j<v+2l$, determine both $F$ and the primitive functional
$\lambda$ modulo $F$.

Over a splitting field of $F$, we can write
$\lambda(g)=\sum_{F(\gamma)=0}c_\gamma g(\gamma)$.
Since the restriction of $\lambda$ to each field component is the
trace pairing with a nonzero element, we have $c_\gamma\ne0$ for
every root $\gamma$ of $F$. If $b=1$, then $z_j$ is a linear
combination of the powers $\gamma^j$ of the $t$ distinct nonzero
roots of $F$. If $b=2$, let $u$ and $a/u$ be the roots of
$Z^2-\gamma Z+a$. These roots are distinct since $F$ is relatively
prime to $X^2-4a$. Distinct values of $\gamma$ give disjoint pairs
of roots. By \eqref{eq:dickson}, we have
$D_j(u+a/u,a)=u^j+(a/u)^j$. Thus in either case we can write
$z_j=\sum_\xi d_\xi\xi^j$, where each $d_\xi$ is nonzero and $\xi$
runs through the $l$ distinct nonzero roots of the polynomial
\[
 P(Z)=\begin{cases}F(Z),& b=1,\\ Z^tF(Z+a/Z),& b=2.\end{cases}
\]
By the choice of $L$, we also have $P(1)\ne0$.

Let $V=(\xi^i)_{0\le i<l,\xi}$ be the Vandermonde matrix associated
with the roots of $P$. The matrix $(z_{v+i+j})_{0\le i,j<l}$ is
nonsingular, since it is equal to
$V\operatorname{diag}(d_\xi\xi^v)V^{\mathsf T}$.
As $P$ is monic, the $l$ equations
$\sum_{j=0}^l [Z^j]P\,z_{v+i+j}=0$ for $0\le i<l$ determine $P$
uniquely. The roots of $P$ determine those of $F$. The first $l$
values of $z_j$ determine the coefficients $d_\xi$ by the
nonsingularity of $V$, and hence determine $\lambda$. This proves
the claim.

Suppose that $4l\le R$. We divide the first $4l$ indices into two
consecutive blocks of length $2l$. For either block, the sum of
the squares of the products of $u_\theta(z_j)$ over all pairs
$(F,\lambda)$ with $\deg F=t$ is at most
$(\sum_z u_\theta(z)^2)^{2l}=1$, by the above claim. Hence the
Cauchy--Schwarz inequality gives an upper bound of one for the sum
of the products over the first $4l$ indices.

Each subsequent block of $l+1$ consecutive indices contains at
least one $j$ with $z_j\ne0$, by the nonsingularity of $V$.
If $q\ge3$, the corresponding factor is at most $2/q\le2^{-1/2}$.
If $q=2$, the values in the block cannot all be one, since the
recurrence relation would imply $P(1)=0$. Thus in this case the
product over the block is at most $u_\theta(0)u_\theta(1)\le1/2$.
Since every factor is at most one, we obtain
\[
 \sum_{\deg F=t}\beta(F)
 \le 2^{-\lfloor(R-4bt)/(bt+1)\rfloor/2}.
\]

We now write $M=FH$. By the definition of $C_q$, we have
$3^{\omega(F)}\le C_q q^{t/2}$. Moreover,
$\sum_{\deg H=j}3^{\omega(H)}\le\binom{j+2}2q^j$.
Indeed, each assignment of the irreducible divisors of $H$ to three
labelled sets gives an ordered triple of monic polynomials of total
degree $j$ and product $H$. It follows that the left-hand side of
\eqref{eq:sieve-rem} is at most
\[
 C_q q^R(R+1)^3
 \sum_{1\le t\le R/(4b)}
 q^{-t/2}\,2^{-\lfloor(R-4bt)/(bt+1)\rfloor/2},
\]
where we have used $\sum_{j\le R}\binom{j+2}2=\binom{R+3}3\le(R+1)^3$.
Since $t+\lfloor(R-4bt)/(bt+1)\rfloor\ge
t+(R+4)/(bt+1)-5\ge2\sqrt{R/b}-6$, we obtain \eqref{eq:sieve-rem}.

\subsection{Application of the Selberg sieve}

We give the details of the sieve argument in order to obtain an
explicit upper bound. Let $z=\lfloor R/(8b)\rfloor$ and let
$\mathcal S$ be the set of the above moduli of degree at most $z$,
including $1$. Denote by $\mu$ the polynomial M\"obius function and put
\[
 \Psi(D)=\prod_{\pi\mid D}(|\pi|-1),\qquad
 J=\sum_{D\in\mathcal S}\frac1{\Psi(D)},\qquad
 \lambda_E=\frac{|E|}{J}\sum_{\substack{D\in\mathcal S\\ E\mid D}}
 \frac{\mu(D/E)\mu(D)}{\Psi(D)}.
\]
We have $\lambda_1=1$ and $|\lambda_E|\le1$ for $E\in\mathcal S$.
To prove the latter inequality, we write $D=EH$ in the last sum.
For each divisor $T$ of $E$, the modulus $TH$ belongs to $\mathcal S$.
As $H$ and $T$ vary, the products $TH$ are distinct since
$\gcd(E,H)=1$. The inequality now follows from
$\sum_{T\mid E}1/\Psi(T)=|E|/\Psi(E)$.
By M\"obius inversion, we have
$\sum_{E\in\mathcal S,\,D\mid E}\lambda_E/|E|=\mu(D)/(J\Psi(D))$.
Using $|\gcd(E,F)|=\sum_{D\mid E,\,D\mid F}\Psi(D)$, we obtain
\[
 \sum_{E,F\in\mathcal S}\frac{\lambda_E\lambda_F}
 {|\operatorname{lcm}(E,F)|}
 =\sum_{D\in\mathcal S}\Psi(D)
 \left(\sum_{\substack{E\in\mathcal S\\D\mid E}}
 \frac{\lambda_E}{|E|}\right)^2=\frac1J .
\]
If $f$ is irreducible of degree $N$, then
$(\sum_{E\in\mathcal S,\,E\mid f}\lambda_E)^2=1$, since $z<N$.
We sum this square over all $f\in\mathcal A$. Each least common
multiple $M$ of two elements of $\mathcal S$ has degree at most
$2z$ and occurs for at most $3^{\omega(M)}$ ordered pairs. By
\eqref{eq:sieve-rem}, the number of irreducible polynomials in
$\mathcal A$ is at most $A/J+C_q q^R(R+1)^4 2^{3-\sqrt{R/b}}$.

It remains to give a lower bound for $J$ and an upper bound for $A$.
By unique factorization, the generating function for all monic
squarefree polynomials is $\prod_\pi(1+u^{\deg\pi})=(1-qu^2)/(1-qu)$.
Thus the sum of their reciprocal norms up to degree $z$ is at least
$(1-q^{-1})(z+1)$. Factoring out the irreducible divisors of $L$
and using $1/\Psi(D)\ge1/|D|$, we obtain
\[
 J\ge\frac{(1-q^{-1})(z+1)}
 {\prod_{\pi\mid L}(1+|\pi|^{-1})}
 \ge\frac{(1-q^{-1})(z+1)}{(1+q^{-1})^{b+1}}.
\]
Since $u_\theta(0)^2=1-4(q-1)q^{-2}\sin^2(\theta/2)$ and
$\sin(|\theta|/2)\ge|\theta|/\pi$ for $-\pi\le\theta\le\pi$,
Fourier inversion and the Gaussian integral give
\[
 \frac{A}{q^R}\le\int_{-\pi}^{\pi}u_\theta(0)^R\frac{d\theta}{2\pi}
 \le\frac{q}{\sqrt{(q-1)R}}.
\]
For $b=2$ we have $R=N-1$ and $J\ge R/108$, which proves
Theorem~\ref{thm:dickson}. For $b=1$ we have $R=N$ and $J\ge N/36$.
Hence we obtain the following explicit form of \eqref{eq:single-weight}.
\begin{equation}\label{eq:sieve-explicit}
 I_q(N,k)\le q^N\left(
 \frac{36q}{N\sqrt{(q-1)N}}+C_q(N+1)^4\,2^{3-\sqrt N}
 \right).
\end{equation}

\section{A uniform local estimate for the ordinary coefficient weight}
\label{app:local}

Car and Mauduit~\cite{CarMauduit} studied exponential sums associated
with the weight of an irreducible polynomial and obtained a local
asymptotic formula near the mean. In this appendix, we first approximate
the weight distribution by a binomial distribution and then deduce
the corresponding Gaussian estimate. Both error bounds are absolute
and uniform over the full range of admissible weights. We use the
notation of Section~\ref{sec:prelim}.

\begin{theorem}\label{thm:local}
Let $q$ be fixed and let $N>1$. There exists a constant $c_q>0$
such that, uniformly for all admissible weights $k$, we have
\begin{align}
 P_N(k)&= b_q\binom{N-1}{k-2}\frac{(q-1)^{k-2}}{q^{N-1}}
                +O_q\big(\exp(-c_q\sqrt N)\big),\label{eq:binomial}\\
 &=\frac{b_q}{\sqrt{2\pi}\,\sigma_N}
       \exp\left(-\frac{(k-\mu_N)^2}{2\sigma_N^2}\right)
                +O_q(N^{-1}).\label{eq:local}
\end{align}
For every other integer $k$, we have $P_N(k)=0$.
\end{theorem}

We devote the next five subsections to the proof of
Theorem~\ref{thm:local}. Let $\mathcal M_j$ denote the set of monic
polynomials of degree $j$ over $\F_q$, and let $\mathbb E$ denote
the uniform average over the indicated set. Fix a nontrivial additive
character $\psi$ of $\F_q$. For $\theta\in\mathbb R$, put
\[
 w(x)=\exp(i\theta\mathbf{1}_{x\ne0}),\qquad
 W(F)=e^{i\theta\wt(F)},\qquad
 \widehat w(y)=\mathbb E_{x\in\F_q}w(x)\psi(-xy).
\]
By direct calculation and Parseval's identity,
\[
 \widehat w(0)=\frac{1+(q-1)e^{i\theta}}q,\qquad
 \widehat w(y)=\frac{1-e^{i\theta}}q\quad(y\ne0),\qquad
 \sum_y|\widehat w(y)|^2=1.
\]
Let $\rho=\max_y|\widehat w(y)|$, $L=\sum_y|\widehat w(y)|$
and $J=[-\pi/b_q,\pi/b_q]$. Then $\rho<1$ for $\theta\in J\setminus\{0\}$.
We shall compare the characteristic function of $P_N$ on $J$ with
\begin{equation}\label{eq:local-model}
 B_N(\theta)=e^{2i\theta}\widehat w(0)^{N-1}.
\end{equation}
Indeed, $B_N(\theta)$ is the mean of $W(F)$ over the polynomials
$F\in\mathcal M_N$ with $F(0)\ne0$, since the $N-1$ intermediate
coefficients are independent and uniformly distributed over $\F_q$.

\subsection{A convolution decomposition}

Let $\Lambda$ and $\mu$ denote the von Mangoldt and M\"obius functions
on monic polynomials, respectively. Thus $\Lambda(P^j)=\deg P$ for
each monic irreducible polynomial $P$ and each $j\ge1$, and
$\Lambda(F)=0$ otherwise. Taking the logarithmic derivative of
\[
 \prod_P(1-u^{\deg P})^{-1}=(1-qu)^{-1}
\]
gives $\sum_{F\in\mathcal M_N}\Lambda(F)=q^N$. The contribution of
proper prime powers is at most $\sum_{d\mid N,\,d<N}q^d=O_q(q^{N/2})$.
Hence, for any function $V$ with $|V|\le1$,
\[
 \frac1{\Pi_N}\sum_{\substack{P\in\mathcal M_N\\P\ \mathrm{irreducible}}}
 V(P)=\mathbb E_{F\in\mathcal M_N}\Lambda(F)V(F)+O_q(q^{-N/2}).
\]

We may assume that $N$ is sufficiently large. Put $U=\lfloor N/100\rfloor$
and use subscripts to indicate restrictions on the degrees of the
arguments. Let $*$ denote Dirichlet convolution on monic polynomials.
From $\deg=\mathbf{1}*\Lambda$ and $\mu*\mathbf{1}=\mathbf{1}_{F=1}$,
we obtain Vaughan's identity on $\mathcal M_N$ in the form
\begin{equation}\label{eq:local-vaughan}
 \Lambda=\mu_{\le U}*\deg
       -\mu_{\le U}*\Lambda_{\le U}*\mathbf{1}
       +(\mu_{>U}*\mathbf{1})*\Lambda_{>U}.
\end{equation}
Indeed, the first two terms add up to
$\mu_{\le U}*\mathbf{1}*\Lambda_{>U}$, and $\Lambda_{>U}=\Lambda$
in degree $N$.

To estimate $\mathbb E_{F\in\mathcal M_N}\Lambda(F)V(F)$, we group
the factors according to their degrees. It suffices to estimate $O(N)$
averages of the form
\[
 \mathbb E_{A\in\mathcal M_a,\,B\in\mathcal M_b}
       c(A)d(B)V(AB),\qquad a+b=N.
\]
In the first two terms of \eqref{eq:local-vaughan}, we have $a\le2U$
and $d(B)$ is constant on $\mathcal M_b$. In the last term, $a,b>U$.
In all three terms the normalized $L^2$ norms of $c$ and $d$ are
bounded by a fixed power of $N$. To see this, let $\tau(F)$ denote
the number of monic divisors of $F$. Each coefficient at $F$ has
modulus at most $(N+1)\tau(F)$. Since $(e+1)^2\le\binom{e+3}3$
for $e\ge0$, comparison at each prime power gives
$\tau^2\le\mathbf{1}*\mathbf{1}*\mathbf{1}*\mathbf{1}$. It follows
that $\mathbb E_{F\in\mathcal M_j}\tau(F)^2\le\binom{j+3}3$.

\subsection{Frequencies away from zero}

Fix $\theta_0>0$. For $\theta\in J$ with $|\theta|\ge\theta_0$,
we have $\rho\le\rho_0<1$, where $\rho_0$ depends only on $q$ and
$\theta_0$. We shall show that the averages above with $V=W$ are
exponentially small in $N$, uniformly for these values of $\theta$.

First suppose that $a\le2U$ and fix $A\in\mathcal M_a$. Write
$A=X^{a-a'}A_0$, where $\deg A_0=a'$ and $A_0(0)\ne0$. Since
$\wt(AB)=\wt(A_0B)$, we expand $w$ in a Fourier series at each
of the $a'+b$ coefficients below the leading coefficient of $A_0B$.
By orthogonality in the $b$ free coefficients of $B$, only the
vectors $z\in\F_q^{a'+b}$ satisfying
\[
 \sum_{i=0}^{a'}([X^i]A_0)\,z_{i+j}=0
 \qquad(0\le j<b)
\]
can contribute. As $A_0$ is monic and $A_0(0)\ne0$, the
first $a'$ entries determine $z$ uniquely, as do the last $a'$. These two
blocks are disjoint. We bound each of the remaining $b-a'$ factors
by $\rho$ and apply the Cauchy--Schwarz inequality to the products
over the two blocks. By Parseval's identity, the sum of the squared
moduli of either product over the contributing vectors is at most
one. Thus
\[
 \left|\mathbb E_B W(AB)\right|\le \rho^{b-a'}.
\]
This also holds for $a'=0$, in which case only $z=0$ contributes.

Next suppose that $a,b>U$. Put $m=\min(a,b)$ and
$t=\lfloor m/12\rfloor$. We vary the $t$ lowest coefficients of
$A$ and the $t$ highest coefficients of $B$ below the leading term.
Let $K$ and $H_0$ be uniformly distributed over the polynomials of
degree less than $t$, including zero. We take $A,B,K,H_0$ to be
mutually independent. Put $H=X^{b-t}H_0$ and define
\[
 \mathcal B=\mathbb E_{A,B,K,H_0}
  W(AB)\overline{W((A+K)B)W(A(B+H))}
        W((A+K)(B+H)).
\]
Then
\begin{equation}\label{eq:local-box}
 \big|\mathbb E_{A,B}c(A)d(B)W(AB)\big|
 \le \|c\|_2\|d\|_2\,\mathcal B^{1/4}.
\end{equation}
Indeed, fix the remaining coefficients of $A$ and $B$. Applying
the Cauchy--Schwarz inequality successively in the two sets of
varying coefficients gives the product of the two conditional
$L^2$ norms and the fourth root of the conditional average defining
$\mathcal B$. This conditional average is nonnegative, since it is
the mean over $A,K$ of
$\big|\mathbb E_B W(AB)\overline{W((A+K)B)}\big|^2$ with the same
coefficients fixed. Now average over the fixed coefficients and
apply the Cauchy--Schwarz inequality once more. The two conditional
norms are independent, and the mean of the square root of the
conditional average is at most $\mathcal B^{1/2}$. This proves
\eqref{eq:local-box}.

Consider the contribution of the coefficient of $X^j$ to the
product defining $\mathcal B$. It is one unless
$j\in J_b=\{b-t,\ldots,b+t-1\}$, since $X^{b-t}$ divides $AH$
and $KH$, while $\deg(KB),\deg(KH)<b+t$. On $J_b$ the coefficients
of $KB,AH,KH$ are determined by $K,H_0$, the $2t$ lowest coefficients
of $A$ and the $2t$ highest coefficients of $B$ below the leading
term.

Write $a_i=[X^i]A$, $b_i=[X^i]B$ and put
\[
 D=(K,H_0),\qquad
 T=(a_0,\ldots,a_{2t-1},b_{b-1},\ldots,b_{b-2t}),\qquad
 \mathbf C=([X^j]AB)_{j\in J_b}.
\]
For $j\in J_b$, put $u_j=[X^j]KB$, $v_j=[X^j]AH$ and
$z_j=[X^j]KH$. With $D$ and $T$ fixed, define
\[
 F_{D,T}(\mathbf x)=\prod_{j\in J_b}
 w(x_j)\overline{w(x_j+u_j)w(x_j+v_j)}
 w(x_j+u_j+v_j+z_j).
\]
Then $\mathcal B=\mathbb E F_{D,T}(\mathbf C)$. Let $\mathbf Z$ be
uniformly distributed on $\F_q^{2t}$ and independent of $A,B,K,H_0$.
We first show that, uniformly in the values of $D$ and $T$,
\[
 \mathbb E\big[F_{D,T}(\mathbf C)\mid D,T\big]
 =\mathbb E_{\mathbf Z}F_{D,T}(\mathbf Z)+O(q^{6t-m}).
\]

Consider a nonzero linear combination of the entries of $\mathbf C$,
and let $j_0$ be the largest index with a nonzero multiplier. The
matrix of its bilinear part in the remaining coefficients has
row indices $2t\le i<a$ and column indices $0\le j<b-2t$. All
entries with $i+j=j_0$ are equal and nonzero, and those with
$i+j>j_0$ vanish. The number of entries on this antidiagonal is
\[
 \min(a-1,j_0)-\max(2t,j_0-b+2t+1)+1\ge m-4t.
\]
They therefore give a triangular minor of order at least $m-4t$
after reversing the columns. By orthogonality, averaging the
additive character of the linear combination over one set of
variables gives zero unless the other set satisfies a system of
affine equations of rank at least $m-4t$. Hence the corresponding
Fourier coefficient has modulus at most $q^{4t-m}$. Since
$|F_{D,T}|\le1$, each of its normalized Fourier coefficients has
modulus at most one. Summing over the $q^{2t}-1$ nonzero frequencies
proves the claim.

We now average over $T$, keeping only $D=(K,H_0)$ fixed. By the
law of iterated expectations and the independence of $T$ and $D$,
\[
\begin{aligned}
 \mathbb E\big[F_{D,T}(\mathbf C)\mid D\big]
 &=\mathbb E\big[\mathbb E[F_{D,T}(\mathbf C)\mid D,T]\mid D\big]\\
 &=\mathbb E_{T,\mathbf Z}F_{D,T}(\mathbf Z)+O(q^{6t-m}).
\end{aligned}
\]
In the last average, the two blocks of $T$ are independent and
uniformly distributed on $\F_q^{2t}$, and both are independent
of $\mathbf Z$. We use this independence to evaluate the product.

Except on a set of probability $O(q^{-t/2})$, we have $K,H_0\ne0$
and the least index $l$ of a nonzero coefficient of $H_0$ satisfies
$l\le t/2$. Fix such $K,H_0$ and put $j_K=\deg K$. Only the indices
in the interval $[b-t+l,b+j_K]$ can now contribute a factor different
from one. Put $s=t+j_K-l$, so that $t/2\le s\le 2t-1$.
In increasing order of the indices, the $s+1$ coefficients of $AH$
on this interval are triangular linear forms in $a_0,\ldots,a_s$
with diagonal entry $[X^l]H_0\ne0$. The coefficient of $X^{b+j_K}$
in $KB$ is $[X^{j_K}]K$, since $B$ is monic. In decreasing order,
the remaining $s$ coefficients of $KB$ on the interval are triangular
affine forms in $b_{b-1},\ldots,b_{b-s}$ with diagonal entry
$[X^{j_K}]K\ne0$. Both triangular maps are invertible. Thus, in the
average over $T$, all these coefficients of $AH$ and $KB$, apart
from the indicated leading coefficient of $KB$, are jointly
independent and uniform over $\F_q$.

Consequently, $\mathbb E_{T,\mathbf Z}F_{D,T}(\mathbf Z)$ factors
as a product of averages over the individual indices. For
$b-t+l\le j<b+j_K$, the corresponding factor is
\[
 \mathbb E_{x,u,v\in\F_q}
 w(x)\overline{w(x+u)w(x+v)}w(x+u+v+z)
 =\sum_y|\widehat w(y)|^4\psi(yz),
\]
where $z=z_j$ is fixed by $D$. By Parseval's identity, each of
these $s$ factors has modulus at most $\rho^2$. The factor at
$j=b+j_K$ has modulus at most one. Thus the product has modulus
at most $\rho^{2s}\le\rho^t$. Averaging over $D$ and including
the exceptional set and the error in the replacement, we obtain
\[
 \mathcal B\ll \rho^t+q^{-t/2}+q^{6t-m}.
\]
Since $m>U$, this bound and \eqref{eq:local-box} give exponential
decay in the second case as well. The desired estimate now follows
from \eqref{eq:local-vaughan}.

\subsection{Additive characters of the coefficient vector}

For $\xi\in\F_q^N$, put
\[
 e_\xi(F)=\psi\left(\sum_{j=0}^{N-1}\xi_j[X^j]F\right),
 \qquad S(\xi)=\mathbb E_{F\in\mathcal M_N}\Lambda(F)e_\xi(F).
\]
Let $D=\sum_{i=0}^dD_iX^i$ be monic and let $s\ge0$ be an integer.
We say that $(D,s)$ is a short representation of $\xi$ if
$d+s\le2U$ and
\begin{equation}\label{eq:local-recurrence}
 \sum_{i=0}^{d} D_i\xi_{i+j}=0\qquad(0\le j<N-d-s).
\end{equation}
We allow $D=1$. The recurrence imposes no condition on the last
$s$ entries of $\xi$.

We first prove that if $\xi$ has no short representation, then
\begin{equation}\label{eq:local-large-rank}
 |S(\xi)|\ll_q N^{C}q^{-U/2}
\end{equation}
for some absolute constant $C$. In the first two terms of
\eqref{eq:local-vaughan}, the mean of $e_\xi(AB)$ over $B$ vanishes
by orthogonality, since otherwise \eqref{eq:local-recurrence} would
hold with $D=A$ and $s=0$. In the third term, let $v$ be the rank
of the matrix
\[
 M=(\xi_{i+j})_{0\le i<a,\,0\le j<b}
\]
of the bilinear part of the phase. Absorbing the affine terms into
$c$ and $d$, we obtain
\[
 \big|\mathbb E_{A,B}c(A)d(B)e_\xi(AB)\big|
 \le\|c\|_2\|d\|_2q^{-v/2}.
\]
Indeed, apply the Cauchy--Schwarz inequality in $A$ and expand the
square of the inner average over $B$. By orthogonality only pairs
$B,B'$ whose coefficient vectors differ by an element of $\ker M$
remain. Such pairs have density $q^{-v}$, and for each fixed
difference the mean of $|d(B)d(B')|$ is at most $\|d\|_2^2$.

It remains to show that $v\ge U$. Suppose to the contrary that
$v<U$. A linear dependence among the first $v+1$ rows of $M$
gives a monic polynomial $D$ of degree $d\le v$ such that
$z_j=\sum_i D_i\xi_{i+j}$ vanishes for $0\le j<b$. The matrix
$(z_{i+j})_{0\le i<a-d,\,0\le j<b}$ has rank at most $v$, since
each of its rows is a linear combination of rows of $M$. If the
first nonzero $z_j$ occurs at $j_0\ge b$, the antidiagonal with
$i+j=j_0$ has length $\min(b,N-d-1-j_0)$ and yields a triangular
minor of that order. Here the length is zero if $j_0=N-d-1$, since
$z_{N-d-1}$ lies outside the matrix. As $b>v$, we have
$j_0\ge N-d-1-v$. Thus \eqref{eq:local-recurrence} holds with
$s=v+1$, also when all the $z_j$ vanish. Since $d+s\le2v+1\le2U$,
this gives a short representation, a contradiction. This proves
\eqref{eq:local-large-rank}.

Suppose now that $\xi$ has a short representation. Choose $(D,s)$
with $d+s$ minimal and, subject to this condition, with $s$ minimal.
Define an $\F_q$-linear functional $\lambda$ on $\F_q[X]/(D)$ by
$\lambda(X^j)=\xi_j$ for $0\le j<d$. Here and below we evaluate
$\lambda$ after reduction modulo $D$. Since the sequence
$\lambda(X^j)$ satisfies the recurrence defined by $D$, we have
$\lambda(X^j)=\xi_j$ for $0\le j<N-s$. Hence for $F\in\mathcal M_N$,
\[
 e_\xi(F)=\psi(-\lambda(X^N))\,
  \psi\left(\lambda(F)+\sum_{j=N-s}^{N-1}
        (\xi_j-\lambda(X^j))[X^j]F\right).
\]
The functional $\lambda$ is primitive, in the sense that it does
not factor through reduction modulo any proper divisor of $D$.
Indeed, such a divisor would give a representation with smaller
$d+s$. Likewise, if $s>0$, the linear form in the $s$ coefficients
below the leading term is nonzero, since otherwise $(D,0)$ would
be a short representation.

Put $\phi(D)=|(\F_q[X]/(D))^\times|$, with $\phi(1)=1$. We claim that
\begin{equation}\label{eq:local-hayes}
 S(\xi)=\psi(-\lambda(X^N))\mathbf{1}_{s=0}
            \frac{\mu(D)}{\phi(D)}
         + O_q\big(Nq^{2U-N/2}\big).
\end{equation}
To prove this, we use the Hayes characters modulo $(s,D)$, namely,
the characters of the group
\[
  (\F_q[X]/(D))^\times
   \times \big(1+X\F_q[X]\bmod X^{s+1}\big).
\]
A monic polynomial $F$ coprime to $D$ determines a group element
with coordinates $F\bmod D$ and $X^{\deg F}F(X^{-1})\bmod X^{s+1}$.
Extend each character by zero on polynomials having a common factor
with $D$. For a nontrivial character $\chi$, the polynomial
$L(u,\chi)$ has degree at most $d+s-1$, and its inverse roots have
modulus $1$ or $\sqrt q$ by the Riemann hypothesis for function
fields~\cite[\S3, (3.5)--(3.8)]{Gorodetsky}. Taking the logarithmic
derivative gives
\[
 \left|\sum_{F\in\mathcal M_N}\Lambda(F)\chi(F)\right|
 \le (d+s)q^{N/2}.
\]

The displayed expression for $e_\xi(F)$ defines a function on this
group. Expand it in characters with normalized Fourier coefficients,
each of modulus at most one. Since the group has order
$\phi(D)q^s\le q^{2U}$, the nontrivial characters together contribute
$O_q(Nq^{2U-N/2})$ to $S(\xi)$. The polynomials having a common
factor with $D$ contribute at most $d$ to the unnormalized sum in
absolute value, since only powers of irreducible divisors of $D$
can occur. Thus the main term is the mean of the function on the
group. The mean over the second coordinate vanishes if $s>0$.
For the first coordinate, inclusion-exclusion gives
\[
 \sum_{R\in(\F_q[X]/(D))^\times}\psi(\lambda(R))
  =\sum_{E\mid D}\mu(E)
        \sum_{R\in(E)/(D)}\psi(\lambda(R))=\mu(D),
\]
where $E$ runs through monic divisors of $D$. Indeed, primitivity
implies that $\lambda$ is nonzero on every nonzero ideal of
$\F_q[X]/(D)$. By orthogonality, only $E=D$ contributes. This
proves \eqref{eq:local-hayes}.

\subsection{Summation near the origin}

Expanding $W$ in the $N$ free coefficients of $F$ gives
\[
 \mathbb E_{F\in\mathcal M_N}\Lambda(F)W(F)
   =e^{i\theta}\sum_{\xi\in\F_q^N}
         S(\xi)\prod_{j=0}^{N-1}\widehat w(\xi_j).
\]
By continuity at zero, we may choose $\theta_0>0$, depending only
on $q$, such that $L\le q^{1/500}$ and $|\widehat w(y)|\le1/2$
for all $y\ne0$ whenever $|\theta|\le\theta_0$. In this range the
sum of the absolute values of the Fourier products is $L^N$.
It follows from \eqref{eq:local-large-rank} and \eqref{eq:local-hayes}
that the total contribution of the vectors without a short
representation and of the error terms for the other vectors is
$O_q(e^{-cN})$ for some $c>0$.

The zero vector has $(D,s)=(1,0)$. For the $q-1$ nonzero vectors
supported at position zero, we have $(D,s)=(X,0)$. Their combined
main term, including the zero vector, is
\[
 e^{i\theta}\widehat w(0)^{N-1}
 \left(\widehat w(0)-\frac{1}{q-1}
      \sum_{y\ne0}\widehat w(y)\right)
 =B_N(\theta).
\]
By \eqref{eq:local-hayes}, the remaining nonzero main terms have
$s=0$ and $D$ squarefree with $D\ne1,X$. We estimate their sum
by grouping the vectors according to $d=\deg D$.

For each such vector, the first $2d$ entries of $\xi$ determine
$D$ and $\lambda$. To see this, consider the matrix
$(\xi_{i+j})_{0\le i,j<d}$ of the pairing
$(A,B)\mapsto\lambda(AB)$ on $\F_q[X]/(D)$. Its kernel is an ideal
on which $\lambda$ vanishes, so it is zero by primitivity. Hence
the first $d$ equations of \eqref{eq:local-recurrence} determine
the $d$ unknown coefficients of $D$ uniquely. The first $d$ entries
of $\xi$ then determine $\lambda$ and hence all of $\xi$. Thus the
sum of $\prod_{j=0}^{2d-1}|\widehat w(\xi_j)|$ over these vectors
is at most $L^{2d}$, even when $D$ varies over all the polynomials
under consideration of degree $d$.

Moreover, no block of $d$ consecutive entries starting at $j\ge1$
can vanish identically. Otherwise $\lambda$ would vanish on the
ideal generated by $X^j$ modulo $D$, which is nonzero since $D$
has an irreducible factor different from $X$. Each full block of
length $d$ following the first $2d$ entries therefore contributes
a factor of modulus at most $1/2$. Finally, for squarefree $D$,
\[
 \phi(D)=\prod_{P\mid D}(|P|-1)\gg_q q^{d/2},
 \qquad |P|=q^{\deg P},
\]
since $|P|-1\ge|P|^{1/2}$ for $|P|\ge3$ and there are only
finitely many irreducibles of norm two. Consequently the total
contribution of the remaining main terms is
\[
 \ll_q\sum_{1\le d\le 2U}
     q^{-d/2}L^{2d}\,2^{-\lfloor(N-2d)/d\rfloor}
 \ll_q \exp(-c_q\sqrt N).
\]
For the last inequality, split the sum at $\sqrt N$ and use
$L\le q^{1/500}$.

For $\theta\in J$ with $|\theta|\ge\theta_0$, both the mean of
$\Lambda(F)W(F)$ and $B_N(\theta)$ are exponentially small in $N$.
Combining the two ranges and passing from the von Mangoldt sum
to the mean over irreducibles, we obtain
\[
 \sum_k P_N(k)e^{ik\theta}
    = B_N(\theta)+O_q\big(\exp(-c_q\sqrt N)\big)
    \qquad(\theta\in J),
\]
where we decrease $c_q$ if necessary.

\subsection{Fourier inversion}

Every irreducible polynomial of degree $N>1$ has nonzero constant
coefficient. If $q=2$, it also takes the value one at $1$, so
its weight is odd. Thus $P_N(k)=0$ for every inadmissible $k$.
For admissible $k$, the function
$\sum_jP_N(j)e^{i(j-k)\theta}$ has period $2\pi/b_q$. Fourier
inversion therefore gives
\[
 P_N(k)=\frac{b_q}{2\pi}\int_J B_N(\theta)e^{-ik\theta}\,d\theta
     +O_q\big(\exp(-c_q\sqrt N)\big).
\]
We may extend the integral to $[-\pi,\pi]$ with an exponentially
small error, since $|\widehat w(0)|$ is bounded away from one on
$[-\pi,\pi]\setminus J$. The binomial theorem and
\eqref{eq:local-model} now give \eqref{eq:binomial}.

To deduce \eqref{eq:local}, we expand \eqref{eq:local-model} at
$\theta=0$ and obtain
\[
 e^{-i\mu_N\theta}B_N(\theta)
     =\exp\big(-\sigma_N^2\theta^2/2+O_q(N|\theta|^3)\big).
\]
On a sufficiently small fixed interval about zero, the difference
between this expression and $\exp(-\sigma_N^2\theta^2/2)$ is
$O_q(N|\theta|^3e^{-cN\theta^2})$. Its integral is $O_q(N^{-1})$,
and the integrals outside this interval are exponentially small.
Taking the Fourier transform of the Gaussian gives \eqref{eq:local}
and completes the proof of Theorem~\ref{thm:local}.

\subsection{A prescribed constant coefficient}

\begin{corollary}\label{cor:local-constant}
Let $N>1$ and $a\in\F_q^\times$. Both \eqref{eq:binomial} and
\eqref{eq:local} hold with $P_{N,a}$ in place of $P_N$, uniformly
in $a$.
\end{corollary}

\begin{proof}
We first verify that the set defining $P_{N,a}$ is nonempty.
Let $g$ be the order of $a$. Since $gL_N\mid q^N-1$, the primitive
$gL_N$th roots of unity lie in $\F_{q^N}$. Each has degree $N$
over $\F_q$, as $gL_N>q^{N-1}$. Their $L_N$th powers run through
all elements of order $g$ by the surjectivity of reduction on
units modulo $g$. Hence one of these roots has norm $a$, and its
minimal polynomial has constant coefficient $(-1)^Na$.

For $y\in\F_q$, replace $W(F)$ by $W(F)\psi(yF(0))$ in the proof
of Theorem~\ref{thm:local}. Consider first the estimates away from
zero. When $\deg A\le2U$ and $X\mid A$, the additional factor is
one. If $X\nmid A$, the factor $\widehat w(z_0)$ in the Fourier
expansion becomes $\widehat w(z_0-y)$. This translation preserves
both the sum of the squared moduli and the maximum $\rho$. In
\eqref{eq:local-box} the additional factor in the product defining
$\mathcal B$ is $\psi(yK(0)H(0))=1$, since $X\mid H$.

Near zero, the same translation at position zero preserves $L$
and the bound $L^{2d}$ for the first $2d$ entries. All subsequent
blocks are unchanged. It remains to evaluate the main terms for
$D=1$ and $D=X$. Their sum is
\[
 e^{i\theta}\widehat w(0)^{N-1}
 \left(\widehat w(-y)-\frac1{q-1}
             \sum_{z\ne0}\widehat w(z-y)\right)
 =\frac{B_N(\theta)}{q-1}\sum_{x\ne0}\psi(yx).
\]
We multiply by $\psi(-y(-1)^Na)$ and average over $y$. Thus the mean
of $W(F)\mathbf{1}_{F(0)=(-1)^Na}$ over all monic irreducible
polynomials of degree $N$ is
\[
 \frac{B_N(\theta)}{q-1}+O_q\big(\exp(-c_q\sqrt N)\big).
\]
Dividing by the value of this mean at $\theta=0$ gives the same
estimate for the characteristic function of $P_{N,a}$ as for that
of $P_N$. The result follows by Fourier inversion.
\end{proof}

\end{document}